\documentclass[letterpaper,journal]{IEEEtran}
\usepackage{amsmath}
\usepackage{amsfonts}
\usepackage{amssymb}
\usepackage{dsfont}
\usepackage{mathrsfs}
\usepackage{pxfonts}
\usepackage{pifont}
\usepackage{diagbox}   
\usepackage{listings}
\usepackage{minted}
\usepackage{hyperref}
\usepackage{array}
\usepackage{soul}
\newcolumntype{C}[1]{>{\centering\arraybackslash}p{#1}}
\usepackage{pict2e}
\usepackage{multirow}
\usepackage{graphicx}
\usepackage{wrapfig}
\usepackage{float}
\usepackage{marvosym}
\usepackage{tikz}
\usepackage{wrapfig}
\usepackage{subfig}
\usepackage{amssymb}
\usepackage{tabularx}
\usepackage{stackengine,scalerel}
\usepackage[spaces,hyphens]{xurl}
\usepackage{graphicx}
\usepackage{wrapfig}
\usepackage{float}
\usepackage{tikz}
\usepackage{wrapfig}
\usepackage{enumitem}
\usepackage{booktabs}       
\usepackage{makecell}       
\usepackage{url}
\definecolor{clr1}{RGB}{182, 12, 12}
\definecolor{clr2}{RGB}{180, 170, 252}
\definecolor{clr3}{RGB}{116,69,177}
\usepackage{pifont} 
\newtheorem{proposition}{Proposition}

\newtheorem{theorem}{Theorem}
\newtheorem{assumption}{Assumption}

\usepackage{tabularx}

\usepackage{algorithm}
\usepackage{algpseudocode}
\usepackage{pgfplots}

\pgfplotsset{compat=1.8}

\usepackage{makecell}
\usepackage{amssymb}
\usepackage{pifont}

\newcommand{\rev}[1]{#1}

\definecolor{revtwocolor}{RGB}{0,128,128}
\newcommand{\revtwo}[1]{#1}

\title{IoTAuth: A Secure and Scalable Framework for Decentralized IoT Authentication}
\author{Swagatika~Sahoo,
        Hamidreza~Fereidouni,
        and~Abdelhakim~Senhaji~Hafid%
\thanks{Swagatika Sahoo is with the Department of Computer Science and Engineering, Indian Institute of Information Technology Dharwad, Dharwad, Karnataka 580009, India, and also with the Department of Computer Science and Operations Research, University of Montreal, Montreal, Quebec H3T 1J4, Canada (e-mail: swagatika@iiitdwd.ac.in).}%
\thanks{Hamidreza Fereidouni and Abdelhakim Senhaji Hafid are with the Department of Computer Science and Operations Research, University of Montreal, Montreal, Quebec H3T 1J4, Canada.}}
\begin{document}
\maketitle

\begin{abstract}
The rapid growth of Internet of Things (IoT) devices calls for authentication that is private, scalable and decentralized at the same time. Current frameworks often rely on centralized trust, disclose user data, or incur high computation and communication overhead. This paper proposes IoTAuth, a blockchain-enabled federated authentication framework for IoT systems. IoTAuth integrates four mechanisms. (1) Cheon--Kim--Kim--Song (CKKS) homomorphic encryption evaluates behavioral features on ciphertexts only. \rev{The access decision is derived through masked threshold decryption, so no single party holds the decryption key.} (2) A two-phase validator election based on a Verifiable Random Function and on merit \rev{makes committee selection unpredictable and rotates membership}. (3) \rev{The committee re-executes batched encrypted evaluation and federated training and certifies each batch with one aggregate Boneh--Lynn--Shacham (BLS) signature.} On-chain slashing \rev{penalizes provable faults}. (4) World Wide Web Consortium (W3C) Decentralized Identifiers and Verifiable Credentials \rev{remove the certificate authority (CA) from the runtime authentication path, while enrollment stays anchored in the CA}. We analyze security under the Dolev--Yao adversary model, \rev{covering} Sybil attacks, replay attacks and model poisoning \rev{within the stated scope of each defense}. \rev{On 10 subjects of the CMU Keystroke Dynamics Benchmark Dataset, encrypted federated training matches centralized training (91.94\% versus 91.84\%) and reaches a verification equal error rate of 11.2\%. Hyperledger Caliper measures 36.2 to 42.5 transactions per second per sidechain for request submission. Encrypted evaluation takes 1.97\,s per request on two virtual CPUs and is the main throughput limit, while BLS signing, verification and threshold decryption add only milliseconds.}
\end{abstract}


\section{Introduction}
\label{sec:intro}

The Internet of Things (IoT) is now part of critical systems such as healthcare, transportation and industrial control~\cite{salama2023internet,iot1,iot2}. More than 21 billion devices were connected in 2025, and the number is expected to exceed 39 billion by 2030~\cite{iotanalytics2025}. Users of these systems must authenticate often, and authentication must protect their privacy. Existing mechanisms~\cite{cirani2014iot,zhou2022method} assume stable, user-centric systems with ample resources and do not fit the scale and heterogeneity of IoT networks. Risk-Based Authentication (RBA) evaluates the risk of each attempt in real time. It uses context such as IP address and time~\cite{gavazzi2023study} and behavioral biometrics such as keystroke dynamics~\cite{buriro2021risk}. However, most RBA systems are centralized~\cite{gavazzi2023study,buriro2021risk,wiefling2022pump}. They have single points of failure, raise privacy concerns and do not scale to large IoT environments. Federated RBA~\cite{fereidouni2024f} keeps data local, but it lacks decentralized trust and scalable consensus.

We call this problem the IoT Authentication Trilemma. Authentication must be private, scalable and decentralized, and existing solutions usually satisfy at most two of these properties. Edge computing lowers latency~\cite{edge1,edge2} but gives no decentralized trust. Blockchain gives decentralized, tamper-evident authentication~\cite{shrimali2022blockchain}, but consensus overhead and confirmation delays limit its scalability~\cite{kapassa2021blockchain}. Federated learning (FL)~\cite{salim2022federated,jin2024distributed} and homomorphic encryption (HE)~\cite{reacthe2022,crosssilo2023,nnhe2023,hetal2022} protect data, but HE is costly and needs careful key management. Layered sidechain architectures~\cite{sidechainAccessControl2022,sidechain5G2022} process frequent transactions on sidechains and anchor critical data on a main chain. Systems such as Cumulus~\cite{10197622}, SATI~\cite{sati2023}, FedSC~\cite{fedsc2023}, GroupChain~\cite{groupchain2023} and IIoTAnomaly~\cite{jin2024distributed} improve scalability, but four gaps remain.
\textbf{Gap~1 (static validator selection).} FedSC and IIoTAnomaly select validators statically or by merit. This is predictable and invites targeted compromise.
\textbf{Gap~2 (gradient and feature exposure).} Gradients or features are revealed during training, so gradient inversion~\cite{zhao2020idlg} can reconstruct keystroke patterns and other biometric traits.
\textbf{Gap~3 (no validator accountability).} Most systems have no attributable on-chain penalty (GroupChain's deposit penalty is a partial exception). Byzantine fault tolerant (BFT) protocols tolerate $f=\lfloor (n-1)/3\rfloor$ faulty nodes, but they do not deter rational deviation.
\textbf{Gap~4 (centralized identity).} Identity providers are single points of failure and are open to spoofing and Sybil attacks.

We propose \textbf{IoTAuth}, a three-layer framework that addresses these gaps. An IoT device layer extracts and encrypts features, a permissioned sidechain evaluates risk, and a mainchain anchors proofs periodically. \rev{IoTAuth introduces no new cryptographic primitive. Its novelty lies in how its mechanisms constrain one another.} The contributions are as follows.
\begin{itemize}
  \item IoTAuth uses Cheon--Kim--Kim--Song (CKKS) homomorphic encryption \rev{with a global public key. The validators generate the secret key by distributed key generation and hold it as threshold shares. Devices obtain the access decision through masked threshold decryption, so no single party, including the certificate authority (CA), can decrypt behavioral features (Section~\ref{sub:rba}).}
  \item A two-phase validator election combines Verifiable Random Function (VRF) randomness and rest multipliers for committee selection with a merit score for leader selection. \rev{We give the exact committee-failure probability of the actual weighted rule and compare it with static, merit-only and uniform selection (Sections~\ref{sec:adversary} and~\ref{sec:elecabl}).}
  \item \rev{Batched encrypted evaluation and training are deterministic, so every committee member re-executes them and signs the result. One aggregate Boneh--Lynn--Shacham (BLS) certificate per batch is verified on-chain.} A slashing and reputation contract penalizes provable faults, \rev{and we analyze its incentives (Section~\ref{sec:adversary})}.
  \item W3C Decentralized Identifiers (DIDs)~\cite{reed2020decentralized} and Verifiable Credentials (VCs)~\cite{sedlmeir2021digital} give Sybil-resistant identity with efficient revocation. \rev{Enrollment stays anchored in a CA, but the CA is not on the runtime path and does not hold the CKKS secret key (Section~\ref{sec:cabound}).}
  \item We \rev{analyze} security under the Dolev--Yao model \rev{and check request submission, replay rejection, masked decryption and result delivery in ProVerif. We evaluate the protocol end to end: encrypted federated training with OpenFHE, verification metrics with unseen impostors, the nine contracts on a local Ethereum chain with fault injection and gas, ablations and baselines (Section~\ref{analysis}). The code and contracts are public.}
\end{itemize}

Section~\ref{sec:related} reviews related work. Section~\ref{sec:proposal} presents IoTAuth and its security analysis. Section~\ref{results} describes the implementation, Section~\ref{analysis} reports the results, and Section~\ref{conclusion} concludes. \rev{The supplementary material gives the full symbol tables, derivations and additional experiments.}

\section{Related Work}
\label{sec:related}

\noindent\textbf{Centralized and adaptive authentication.}
Early IoT schemes used passwords~\cite{borjigin2024systematic}, OAuth tokens~\cite{cirani2014iot} and public key infrastructure (PKI) certificates~\cite{zhou2022method}. They depend on centralized trust. RBA~\cite{gavazzi2023study,wiefling2022pump,buriro2021risk} adds behavioral and contextual signals, but it still processes sensitive data on central servers. Federated RBA (F-RBA)~\cite{fereidouni2024f} keeps raw data local. However, model updates can still leak features through gradient inversion~\cite{zhao2020idlg}, and coordination stays centralized.

\noindent\textbf{Blockchain and sidechains.}
Bubbles of Trust~\cite{hammi2018bubbles} and IoT-Passport~\cite{tang2019iot} record authentication events on a ledger. Sidechain designs separate edge-level processing from mainchain coordination. Cumulus~\cite{10197622} reports throughput two to three orders of magnitude above rollup-based designs. Sidechains were also used for 5G networking~\cite{sidechain5G2022}, document management~\cite{sidechainLandRegistry2021} and healthcare access control~\cite{sidechainAccessControl2022}. SATI~\cite{sati2023}, FedSC~\cite{fedsc2023}, GroupChain~\cite{groupchain2023} and IIoTAnomaly~\cite{jin2024distributed} add federated learning or group consensus. \rev{Recent work aggregates blockchain-based DIDs with anonymous credentials~\cite{ding2025avca} and authenticates device firmware with DIDs and VCs on an Ethereum layer-2~\cite{wijesundara2025didauth}. PBFL~\cite{han2025pbfl} and HHB-FL~\cite{hu2026hhbfl} replace the federated server with a blockchain and protect updates with masking or homomorphic encryption. Other protocols build blockchain-assisted authentication on physically unclonable functions, elliptic curves and pseudonyms~\cite{wang2025bcpa,ponnuru2025baap,chen2025lb3as}, or make client updates and aggregation verifiable~\cite{chen2026bvfl}. To our knowledge, none of these works combines encrypted risk evaluation, unpredictable validator selection and slashing of provable faults.}

\noindent\textbf{Privacy-preserving computation and identity.}
ReActHE~\cite{reacthe2022} performs encrypted neural network inference, MASER~\cite{crosssilo2023} uses multi-key HE for federated learning, and HETAL~\cite{hetal2022} performs encrypted transfer learning. Differential privacy (DP)~\cite{mcmahan2017learning,wei2020federated} adds noise to updates and trades accuracy for privacy \rev{(measured in Section~\ref{sec:baselines})}. \rev{Threshold and multiparty variants of HE~\cite{mouchet2021multiparty,boneh2018threshold} let several parties hold key shares. CKKS decryption results must be protected by noise flooding, because they can otherwise leak the secret key~\cite{li2021security,li2022securing}. Proving homomorphic computation with zero-knowledge proofs (ZKPs) is still expensive. One Brakerski--Gentry--Vaikuntanathan (BGV) ciphertext multiplication takes about 196\,s to prove with Groth16~\cite{viand2023verifiable}, and a two-layer BGV computation takes 116 to 167\,s~\cite{atapoor2024verifiable}. The most efficient scheme for BGV and CKKS costs 27 to 36 times the evaluation itself~\cite{zhou2025zhe}. IoTAuth therefore attests evaluation by committee re-execution.} DIDs~\cite{reed2020decentralized} and VCs~\cite{sedlmeir2021digital} give self-sovereign identity, but they have not been combined with scalable blockchain-assisted federated authentication. Table~\ref{tab:rw2} compares the systems, including their reported throughput in transactions per second (TPS). \rev{A feature-level matrix of all frameworks is given in Table~S7 of the supplementary material.}

\begin{table*}[!t]
\centering
\footnotesize
\renewcommand{\arraystretch}{1.25}
\setlength{\tabcolsep}{3pt}
\caption{{Qualitative comparison of blockchain-based IoT authentication systems by privacy mechanism, validator selection, accountability, identity management, and reported throughput/latency. Throughput and latency are quoted from each system's own evaluation setup and are not directly comparable; n/r: not reported.}}
\label{tab:rw2}
{
\begin{tabular}{>{\raggedright\arraybackslash}p{2.1cm}>{\raggedright\arraybackslash}p{3.1cm}>{\raggedright\arraybackslash}p{2.9cm}>{\raggedright\arraybackslash}p{2.5cm}>{\raggedright\arraybackslash}p{3.0cm}>{\raggedright\arraybackslash}p{3.2cm}}
\hline
\textbf{System} & \textbf{Privacy mechanism} & \textbf{Validator selection} & \textbf{Accountability} & \textbf{Identity management} & \textbf{Throughput / latency} \\
\hline
Bubbles of Trust~\cite{hammi2018bubbles} & Auth events logged on a ledger; no private inference & n/a (single ledger) & Ledger audit only & Device tickets signed by a bubble master, checked by an Ethereum contract & n/r (prototype on TestRPC/geth) \\[2pt]
Cumulus~\cite{10197622} & None for inference & Fixed validator set, predetermined leader rotation & Not addressed & Validator public keys stored in the contract & 2--3 orders of magnitude over rollups; about 3,300 tx/s (20 replicas) \\[2pt]
SATI~\cite{sati2023} & Partial (edge-level FL) & Static & None & Attribute-based access control on a sidechain & n/r (lower latency than baselines) \\[2pt]
FedSC~\cite{fedsc2023} & Partial; gradients exposed & Leaders elected by contribution value & None & n/r & n/r (accuracy $+3.2\%$ IID, $+44.23\%$ non-IID over FedAvg) \\[2pt]
GroupChain~\cite{groupchain2023} & None & Group-based (partly dynamic) & Bonus-deposit penalty & n/r & n/r (higher throughput than Bitcoin) \\[2pt]
IIoTAnomaly~\cite{jin2024distributed} & Local DP; model hashes on side chain & Proof-of-accuracy & Open & Contract-based access control & n/r \\[2pt]
\textbf{IoTAuth (ours)} & CKKS encrypted evaluation and training; masked threshold decryption & Two-phase VRF + merit with leadership cap & On-chain slashing (five attributable conditions) & CA-anchored X.509 + DID/VC & 36.2--42.5 TPS per sidechain (submission only); 1.2--6.9 s submission latency; 1.97\,s evaluation per request (0.39\,s with the 64-bit parameters) \\
\hline
\end{tabular}}
\end{table*}

\begin{figure*}[ht]
    \centering
\includegraphics[width=\textwidth, height=0.4\textheight, keepaspectratio]{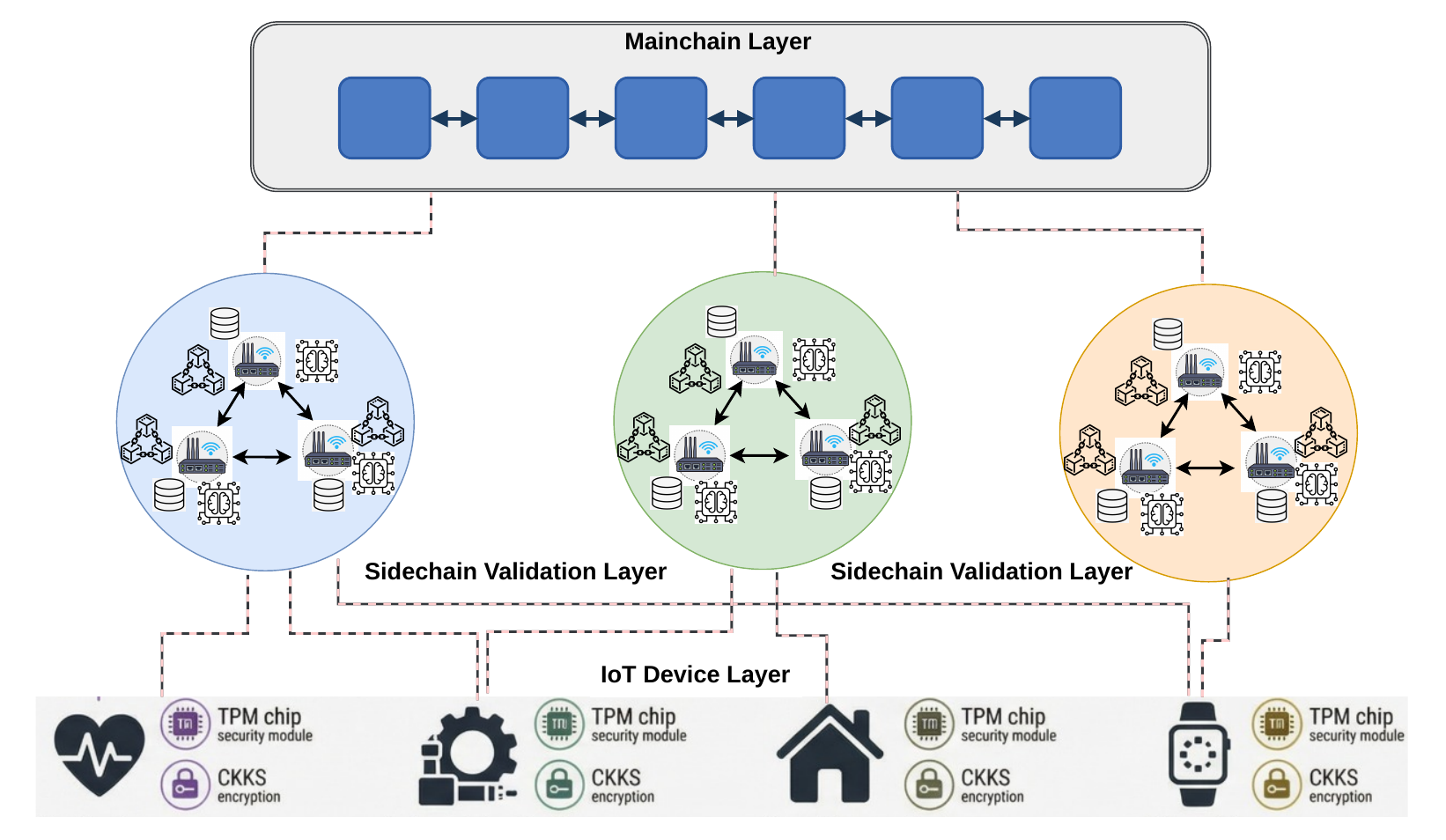}
\caption{\rev{IoTAuth} framework}
    \label{fig:arch}
\end{figure*}

\section{The Proposed IoTAuth Framework}
\label{sec:proposal}

Section~\ref{sec:overview} defines the entities, Section~\ref{sec:architecture} the architecture, and Section~\ref{sub:rba} the encrypted evaluation and access decision. Section~\ref{sub:vrf} presents the election, attested evaluation and slashing, and Section~\ref{sec:workflow} the workflow. Sections~\ref{sec:adversary} and~\ref{sec:cabound} analyze security and the CA trust boundary.

\subsection{Entities and Units}
\label{sec:overview}

\textbf{Certificate Authority (CA).} The CA issues X.509 certificates and VCs to devices, validators and users at registration and publishes $pk_{CA}$ on the mainchain. \rev{It is the trust anchor for enrollment only. It is not on the runtime authentication path and holds no CKKS key. The validators generate the global CKKS key pair $(pk_{SC},sk_{SC})$ by distributed key generation (DKG) and hold $sk_{SC}$ as threshold shares with threshold $\tau$, $t<\tau\le n-t$, where $t$ bounds the Byzantine validators.}
\textbf{IoT devices ($d_i$)} are constrained endpoints that extract behavioral features and submit them for evaluation. \textbf{Users ($u$)} hold registered identities and request access through devices.
\textbf{Validators ($V_j$)} form the permissioned set $\mathcal{V}=\{V_1,\dots,V_n\}$ that runs a sidechain. They stake collateral, present a CA certificate, take part in elections, \rev{hold a share of $sk_{SC}$, and re-execute and sign the leader's work}.
The \textbf{committee $\mathcal{C}_\kappa$} has $K=3f+1$ validators elected for epoch $\kappa$, where $f$ is the number of tolerated Byzantine members. The \textbf{epoch leader $V^*$} is elected from the committee. It performs batched encrypted evaluation, \rev{proposes the Merkle root of each batch,} and computes its sidechain's encrypted training update.
\rev{We use three units. A \emph{request} is one device attempt. A \emph{batch} closes after $\Delta_{batch}$ seconds or $M_{max}$ requests and is the unit of attestation and consensus. An \emph{epoch} of length $\Delta t$ is the unit of election and checkpointing. Supplementary Tables~S1--S6 list the main symbols.}

\subsection{Three-Layer Architecture}
\label{sec:architecture}

IoTAuth has three layers (Fig.~\ref{fig:arch}). It deploys several sidechains in parallel, each with its own validator set and committee, for example one per campus, hospital network or industrial site. \rev{Per-request authentication is local to a sidechain, so no cross-sidechain consensus is needed. Cross-domain operation uses the mainchain: any sidechain can verify a DID/VC, and revocations take effect at mainchain finality. As a consequence, committee safety depends on the validator population of one sidechain (Section~\ref{sec:adversary}), and the global CKKS key is shared by all domains (Section~\ref{sec:cabound}).}

\textbf{IoT device layer.} At bootstrap, the CA provisions each device with
\begin{equation}
  \mathcal{P}_i = \bigl\{
    \mathsf{Cert}_i,\;(pk_i, sk_i),\;
    \mathsf{DID}_i,\;\sigma_{vc_i},\;pk_{SC}
  \bigr\},
  \label{eq:provision}
\end{equation}
where $\mathsf{Cert}_i$ binds the key pair to the device, $sk_i$ never leaves the device's Trusted Platform Module (TPM), $\mathsf{DID}_i$ is registered on the mainchain, $\sigma_{vc_i}$ is a CA-signed VC, and $pk_{SC}$ is the public CKKS key \rev{published by the validators}. The device encrypts and signs each request and enforces the access decision locally \rev{after unmasking its result} (Section~\ref{sub:rba}).

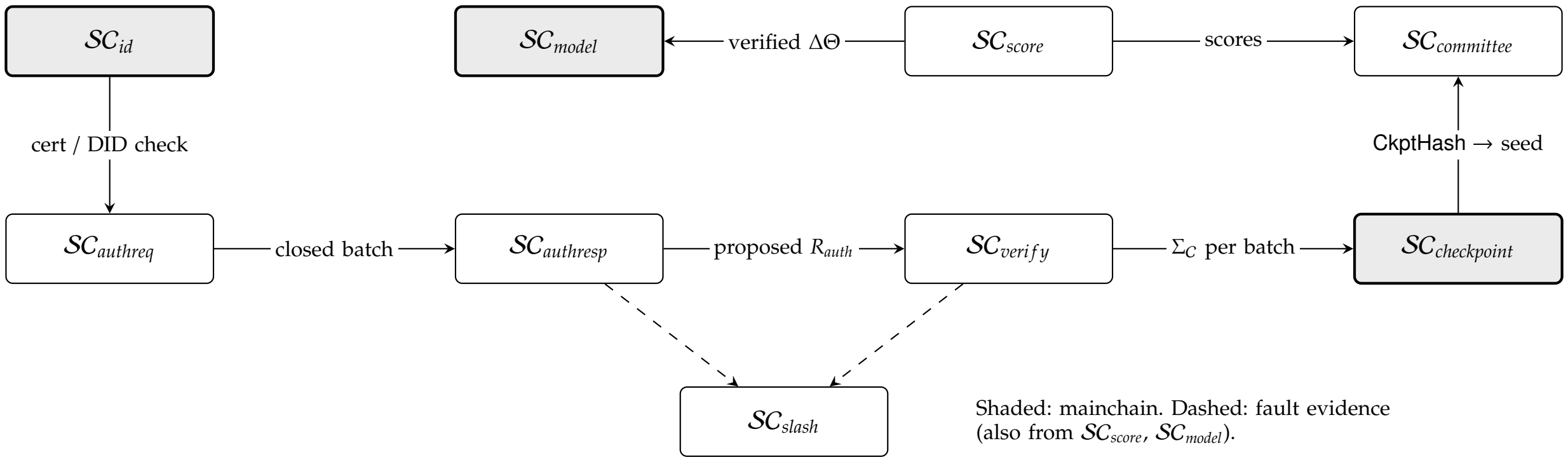
\begin{figure*}[!t]
\centering
\begin{tikzpicture}[scale=0.9, transform shape,
  box/.style={draw=black, text=black, rounded corners=2pt, minimum width=2.4cm, minimum height=0.8cm, font=\footnotesize},
  mainc/.style={box, fill=black!8, thick},
  arr/.style={->, >=stealth, black},
  flt/.style={->, >=stealth, black, dashed},
  lab/.style={font=\scriptsize, text=black, midway, fill=white, inner sep=1.5pt}]
\node[mainc] (id)   at (0,2.4)    {$\mathcal{SC}_{id}$};
\node[box]   (req)  at (0,0)      {$\mathcal{SC}_{authreq}$};
\node[box]   (resp) at (5.2,0)    {$\mathcal{SC}_{authresp}$};
\node[box]   (ver)  at (10.4,0)   {$\mathcal{SC}_{verify}$};
\node[mainc] (ck)   at (15.6,0)   {$\mathcal{SC}_{checkpoint}$};
\node[mainc] (mod)  at (5.2,2.4)  {$\mathcal{SC}_{model}$};
\node[box]   (sc)   at (10.4,2.4) {$\mathcal{SC}_{score}$};
\node[box]   (com)  at (15.6,2.4) {$\mathcal{SC}_{committee}$};
\node[box]   (sl)   at (7.8,-2.0) {$\mathcal{SC}_{slash}$};
\draw[arr] (id) -- (req) node[lab] {cert / DID check};
\draw[arr] (req) -- (resp) node[lab] {closed batch};
\draw[arr] (resp) -- (ver) node[lab] {proposed $R_{auth}$};
\draw[arr] (ver) -- (ck) node[lab] {$\Sigma_\mathcal{C}$ per batch};
\draw[arr] (ck) -- (com) node[lab] {$\mathsf{CkptHash}\rightarrow$ seed};
\draw[arr] (sc) -- (com) node[lab] {scores};
\draw[arr] (sc) -- (mod) node[lab] {verified $\Delta\Theta$};
\draw[flt] (resp) -- (sl);
\draw[flt] (ver) -- (sl);
\node[font=\scriptsize, text=black, align=left, anchor=west] at (9.9,-2.0) {Shaded: mainchain. Dashed: fault evidence\\(also from $\mathcal{SC}_{score}$, $\mathcal{SC}_{model}$).};
\end{tikzpicture}
\caption{{Interaction graph of the nine smart contracts for one epoch.}}
\label{fig:contracts}
\end{figure*}

\textbf{Sidechain validation layer.} The validators run the sidechain in epochs. Every state change (request logging, proposals, certificates, results, scores and slashing) is a transaction processed by a contract. \rev{Signature shares, re-execution and partial decryptions are computed off-chain, and only their aggregate is verified on-chain.} Table~\ref{tab:contracts} lists the nine contracts. \rev{Fig.~\ref{fig:contracts} shows how they interact in one epoch.}

\begin{table}[!t]
\centering
\small
\renewcommand{\arraystretch}{1.2}
\caption{Smart Contracts in IoTAuth}
\label{tab:contracts}
\begin{tabular}{|c|p{6.6cm}|}
\hline
\textbf{Contract} & \textbf{Functionality} \\
\hline
$\mathcal{SC}_{authreq}$
& Logs authentication requests and verifies device signatures
  before forwarding to evaluation. \\
\hline
$\mathcal{SC}_{score}$
& Verifies training claims and maintains validator performance
  and credit scores. \\
\hline
$\mathcal{SC}_{committee}$
& Verifies VRF proofs and executes the two-phase committee
  and leader election. \\
\hline
$\mathcal{SC}_{authresp}$
& \leavevmode\rev{Records the batch root attested by the committee (and verifies the evaluation ZKP in the optional proof mode)} \rev{and stores the verified, masked result}. \\
\hline
$\mathcal{SC}_{verify}$
& Verifies threshold BLS signature $\Sigma_\mathcal{C}$ and
  contribution bitmap $\mathbf{b}$; records supermajority
  consensus in one on-chain transaction. \\
\hline
$\mathcal{SC}_{slash}$
& \leavevmode\rev{Checks on-chain fault evidence (invalid VRF output, failed proof in proof mode, failed training or aggregation check, double signing, processing of a revoked DID)} and enforces stake and reputation
  penalties. \\
\hline
$\mathcal{SC}_{checkpoint}$
& \leavevmode\rev{Verifies the committee certificate over all batch roots of the epoch (or an optional succinct proof over them, Supplementary Section~S-V)} and anchors
  $\mathsf{CkptHash}_\kappa$ to the mainchain. \\
\hline
$\mathcal{SC}_{model}$
& Verifies \rev{the committee-certified} federated aggregation \rev{and the accuracy gate} and updates the
  global model reference \rev{(it also holds the public risk thresholds $\vartheta_k$)}. \\
\hline
$\mathcal{SC}_{id}$
& Manages the DID/VC registry and handles identity revocation. \\
\hline
\end{tabular}
\end{table}

\textbf{Mainchain layer.} The mainchain takes no part in per-request authentication. At epoch boundaries, $\mathcal{SC}_{checkpoint}$ anchors one checkpoint per sidechain, $\mathcal{SC}_{model}$ anchors the \rev{certified} aggregate model update and its hash (not the weights), and $\mathcal{SC}_{id}$ manages identities and revocation. \rev{Each checkpoint feeds the next election seed, so a missing or altered checkpoint breaks the chain of seeds. The seed uses a finalized mainchain block, so a reorganization cannot change it (details in Supplementary Section~S-II).}

\subsection{Encrypted Risk Evaluation and Access Decision}
\label{sec:foundations}
\label{sub:rba}

RBA evaluates the risk of each attempt from contextual signals and behavioral biometrics such as keystroke dynamics~\cite{gavazzi2023study,fereidouni2024enhancing}. The device encrypts the feature vector,
\begin{equation}
  c_i = \mathsf{Enc}_{pk_{SC}}(\vec{f}_i),
  \label{eq:encryption}
\end{equation}
signs $H(c_i)$ with $sk_i$ and submits $(\mathsf{DID}_i, H(c_i), \nu_i, sig_i, \mathsf{Cert}_i, t_\kappa)$ to $\mathcal{SC}_{authreq}$, where $\nu_i$ is a fresh nonce. \rev{Ciphertexts are stored off-chain. The request data also carry the claimed user's $\mathsf{DID}_u$ and signature $sig_u$.} The contract checks the certificate, signatures, timestamp and nonce before it logs the request.

\rev{\textbf{Masked encrypted score.} For a claimed user $u$, the device also encrypts the one-hot selector $\mathbf{e}_u$ and a fresh uniform mask $m_i\in[-R_m,R_m]$ ($R_m=2^{43}$). With the deployed parameters, the three ciphertexts take 12.6\,MB per request. The leader evaluates the one-vs-rest model $\mathcal{R}_\Theta$ (any CKKS-compatible model, from logistic regression to a small neural network) in one single-instruction-multiple-data (SIMD) pass and obtains the masked score}
\begin{equation}
  {z_i^{\mathsf{enc}} \;=\; \big\langle \mathbf{e}_u,\ \mathcal{R}_\Theta(\vec f_i)\big\rangle + m_i } .
  \label{eq:risk_score}
\end{equation}
The leader evaluates all $M$ requests of a closed batch, at a cost linear in $M$, and commits the outputs as a Merkle root $R_{auth}$ (Section~\ref{sub:vrf}). \rev{Devices only encrypt, which takes one pass of the number theoretic transform. CKKS is used as a leveled scheme with fixed depth and no bootstrapping.}

\rev{\textbf{Threshold decryption and local decision.} After consensus on the batch, validators compute partial decryptions with their key shares and add flooding noise. Any $\tau$ shares give the vector of masked scores $z_i=s_i+m_i$, which $\mathcal{SC}_{authresp}$ posts with the quorum certificate. This is the only decryption on the authentication path; the only other one is the training aggregate once per round. Without $m_i$, $z_i$ reveals $s_i$ only with advantage $2^{-\lambda_{stat}}$ ($\lambda_{stat}=40$). The device computes $s_i=z_i-m_i$ and maps it to a risk level with public thresholds $\vartheta_1>\vartheta_2>\vartheta_3$ stored in $\mathcal{SC}_{model}$:}
\[
  r_i=\begin{cases}\text{Low}&s_i\ge\vartheta_1\\ \text{Medium}&\vartheta_2\le s_i<\vartheta_1\\ \text{High}&\vartheta_3\le s_i<\vartheta_2\\ \text{Critical}&s_i<\vartheta_3.\end{cases}
\]
\rev{A high score for the claimed user means low risk. The device grants access on Low and Medium, asks for an additional challenge on High, and denies on Critical. The thresholds are calibrated on impostors who are neither enrolled nor used for testing, at target false acceptance rates (FAR) of 1\%, 5\% and 20\% (Section~\ref{sec:farfrr}). A score within the CKKS error $\epsilon_{\mathsf{CKKS}}$ (measured $8.4\times10^{-4}$) of a threshold gets the more conservative level. The comparison is done in plaintext by the device, so no secure comparison is needed. The leader sees only ciphertexts, a validator sees its key share and the masked values, and only the device learns $s_i$ and $r_i$.}

\rev{\textbf{Key management and cost.} The secret key is never reconstructed. Its shares are refreshed every $T_{ref}$ epochs without changing $pk_{SC}$, and the key pair is rotated every $T_{rot}$ epochs (Section~\ref{sec:cabound}). We rejected re-encryption to the device with a key-switching key, because such a key would let any device recover $sk_{SC}$. Confidentiality holds if fewer than $\tau$ validators collude and CKKS is secure against chosen-plaintext attacks (IND-CPA) under the ring learning with errors (RLWE) assumption. The mask and noise flooding~\cite{li2022securing,boneh2018threshold,mouchet2021multiparty} need modulus headroom that the default 64-bit OpenFHE build lacks. The decision path therefore uses OpenFHE with 128-bit integers ($\log_2Q=323$), which makes evaluation about five times slower (1.97\,s instead of 0.39\,s per request). Flooding gives 30-bit statistical security per decryption. At about 0.5 requests per second and $M=10$, a sidechain decrypts one batch about every 20\,s. A key with $T_{rot}=720$ one-hour epochs then serves about $2^{17}$ decryptions, so the total statistical distance is at most $2^{-13}$ by a union bound. Table~\ref{tab:keys} lists the key material, and Supplementary Section~S-III gives the full parameter analysis. \revtwo{The quorum certificate attests the encrypted result. Correctness of the decrypted value is a separate guarantee, provided by robust threshold decryption: the committee collects more than $\tau$ partial decryptions and cross-checks them, so a malformed share is detected and excluded, and the device also rejects an out-of-range score. A verifiable-decryption proof is optional hardening that makes a faulty share slashable. The partial decryption is the same operation in the $n$-out-of-$n$ and $\tau$-out-of-$n$ settings, so the per-share cost is the same in both settings, which we measured directly (Supplementary Section~S-X and Table~S18).}}

\begin{table}[!t]
\centering
\small
\renewcommand{\arraystretch}{1.15}
\caption{{Key material and responsibilities}}
\label{tab:keys}
{
\begin{tabular}{|p{1.7cm}|p{1.9cm}|p{3.5cm}|}
\hline
\textbf{Key} & \textbf{Holder} & \textbf{Use and lifecycle} \\
\hline
$pk_{SC}$ & public (on-chain) & encryption by devices; announced via $\mathcal{SC}_{id}$ \\
\hline
$sk_{SC}$ & validators, threshold shares ($t<\tau\le n-t$) & created by DKG; never reconstructed; used only for threshold decryption of the masked batch and of the training aggregate; refreshed every $T_{ref}$, rotated every $T_{rot}$ epochs \\
\hline
$sk_i$ & device TPM & signs requests; never leaves the TPM \\
\hline
$m_i$ & device (volatile) & fresh per request; deleted after unmasking \\
\hline
$sk_{CA}$ & CA & identity issuance only; not involved in decryption \\
\hline
\end{tabular}}
\end{table}

\textbf{CA-anchored enrollment.} At registration, the CA issues an X.509 certificate and signs a VC. Sidechain contracts check the certificate in every transaction. The DID and VC give on-chain identity lookup in $O(1)$ contract calls, revocation at mainchain finality through $\mathcal{SC}_{id}$, and portability across sidechains, without an online CA. $\mathcal{SC}_{id}$ stores DID documents, VC hashes and revocation bitmaps. Every contract queries $\mathcal{SC}_{id}$ first, so no revoked or unregistered principal can take part.

\subsection{Election, Attested Evaluation and Slashing}
\label{sub:vrf}

\textbf{Phase~1: VRF-based committee election.} At the start of epoch $\kappa$, $\mathcal{SC}_{committee}$ derives
\begin{equation}
  \mathsf{seed}_\kappa = \mathsf{H}\bigl(
    \mathsf{blockhash}(\kappa{-}1) \;\|\; \mathsf{CkptHash}_{\kappa-1}
  \bigr).
  \label{eq:seed}
\end{equation}
where $\mathsf{CkptHash}_{\kappa-1}$ is the checkpoint of the previous epoch (Eq.~\eqref{eq:CkptHash}) \rev{and the block hash is from a finalized mainchain block}. No participant can know or bias the seed in advance. Each validator computes a VRF output $y_j$ on the seed. For rotation, the contract assigns a rest multiplier from the public participation history,
\begin{equation}
  \rho_j = \begin{cases}
    0.05 & \text{if } V_j \text{ was Leader in epoch } \kappa{-}1 \\
    0.30 & \text{if } V_j \text{ was in Committee in epoch } \kappa{-}1 \\
    1.00 & \text{if } V_j \text{ rested 1 epoch} \\
    1.20 & \text{if } V_j \text{ rested 2 epochs} \\
    1.50 & \text{if } V_j \text{ rested } {\geq}\,3 \text{ epochs}
  \end{cases}
  \label{eq:rho}
\end{equation}
These values are design parameters. Any values with $\rho_{\text{leader}}\ll\rho_{\text{committee}}<1\le\rho_{\text{rest-1}}<\rho_{\text{rest-2}}<\rho_{\text{rest-}\ge3}$ give the same qualitative rotation, because a more-rested validator stochastically dominates a less-rested one. The committee is the top-$K$ set of weighted scores,
\begin{equation}
  \mathcal{C}_\kappa = \mathop{\arg\,\mathrm{top}\text{-}K}_{j \in \mathcal{V}\setminus\mathcal{B}_\kappa}\ \rho_j\, y_j,
  \qquad K = 3f{+}1,
  \label{eq:committee}
\end{equation}
where $\mathcal{B}_\kappa$ is the ban list.
\rev{\textbf{Two configurations.} This weighted rule (configuration~W) is not uniform sampling. Because the multipliers are public, an adversary that places corruptions using the history can raise the failure probability (Section~\ref{sec:adversary}). In configuration~U, the committee is a uniform VRF sample ($\rho_j\equiv1$), and the multipliers and cooldown apply only to leader eligibility. Configuration~U stays exactly hypergeometric even against a mobile adversary, and we recommend it when such an adversary is in scope. New validators start at $\rho_j=1.00$. \revtwo{To make the choice explicit: use configuration~W only under a static or slowly adaptive adversary (A2), for example a permissioned deployment with vetted validators and slow membership change, where it additionally removes committee overlap between consecutive epochs (0.31 to 0.00, Table~\ref{tab:elec}). Use configuration~U when the adversary can read the public participation history and re-target corruptions within an epoch, or when the operator cannot bound the adversary's adaptivity. Configuration~U keeps the exact hypergeometric safety of Table~\ref{tab:csafety} at the cost of the overlap-removal benefit, and is the safe default for open or weakly vetted validator sets.}}

\textbf{Phase~2: merit-based leader election.} Each member receives the score
\begin{equation}
  \mathcal{L}_j
  = \underbrace{{0.5} \cdot \mathsf{Perf}_j}_{\text{(A) Performance}}
  + \underbrace{{0.2} \cdot \mathsf{Cred}_j}_{\text{(B) Credits}}
  + \underbrace{{0.3} \cdot \mathsf{Fair}_j}_{\text{(C) Fairness}},
  \label{eq:leaderscore}
\end{equation}
read from $\mathcal{SC}_{score}$; no validator reports its own score. $\mathsf{Perf}_j$ is the average authentication-accuracy score of the last three epochs, committed only after threshold BLS verification. $\mathsf{Cred}_j$ sums credits for successful leadership ($\mathsf{score}\ge70$), decayed by $\delta=0.86$ per epoch. $\mathsf{Fair}_j$ is 10 if $V_j$ never led, 5 if it has not led for at least five epochs, and 0 otherwise. The leader is
\begin{equation}
  V^* = \arg\max_{V_j \in \mathcal{C}_\kappa \setminus {\mathcal{U}_\kappa}}
  \mathcal{L}_j,
  \label{eq:leader}
\end{equation}
\rev{where $\mathcal{U}_\kappa$ contains the validators that led in the last $W=50$ epochs. In particular, the leader of epoch $\kappa-1$ cannot lead epoch $\kappa$ (cooldown). If $\mathcal{C}_\kappa\setminus\mathcal{U}_\kappa=\emptyset$, only $V^*_{\kappa-1}$ is excluded. With the first weights (0.6/0.3/0.1) and no cap, the busiest validator led 18.0\% of epochs in simulation. The weights 0.5/0.2/0.3 with the cap lower this to 1.9\% and the Gini coefficient of leader counts from 0.92 to 0.45. The mean leader quality is 85.9, against 93.5 for the uncapped 0.6/0.3/0.1 rule and 78.1 for the population (Section~\ref{sec:elecabl}).} Algorithm~\ref{alg:election} gives the complete election.

\begin{algorithm}[ht]
\caption{Blockchain-Enforced Two-Phase Committee and Leader Election}
\label{alg:election}
\begin{algorithmic}[1]
\Require Validators $\mathcal{V}$, $|\mathcal{V}|=n$, threshold $f$, committee size $K=3f+1$
\Require Ban list $\mathcal{B}_\kappa$, history $\{h_j\}$, previous leader $V_{\kappa-1}^{*}$, seed $\mathsf{seed}_\kappa$
\Require \rev{$K$ and $t/n$ such that the committee failure probability $\Pr[X>f]$ (Eq.~\eqref{eq:committee-safety}, Table~\ref{tab:csafety}) is acceptable (Assumption~\ref{asm:global-honesty})}
\Ensure Committee $\mathcal{C}_\kappa$ and leader $V^{*}$
\Statex \textbf{Phase I: Committee Formation}
\For{each $V_j\in\mathcal{V}\setminus\mathcal{B}_\kappa$}
    \State $(y_j,\pi_j)\gets\mathsf{VRF.Prove}(sk_{VRF}^j,\mathsf{seed}_\kappa)$
    \If{$\mathsf{VRF.Verify}(pk_{VRF}^j,\mathsf{seed}_\kappa,y_j,\pi_j)=1$}
        \State $\tilde y_j\gets \rho_j\cdot y_j$ \Comment{$\rho_j$ per Eq.~\eqref{eq:rho}, based on $V_j$'s participation history $h_j$ \rev{(configuration U: $\rho_j\equiv 1$)}}
    \EndIf
\EndFor
\If{eligible validators $<K$} \Return Abort epoch \EndIf
\State $\mathcal{C}_\kappa\gets \text{Top-}K$ eligible validators; store $\mathcal{C}_\kappa$ on-chain
\Comment{\rev{$\mathcal{C}_\kappa$ is a weighted-VRF top-$K$ subset of the eligible pool; its failure probability is given by Eq.~\eqref{eq:committee-safety} in configuration U and by the weighted-rule analysis of Section~\ref{sec:adversary} (Table~S14) in configuration W, not guaranteed by construction}}
\Statex \textbf{Phase II: Leader Election}
\For{each $V_j\in\mathcal{C}_\kappa\setminus{\mathcal{U}_\kappa}$}
    \State $\mathcal{L}_j\gets{0.5}\,\mathsf{Perf}_j+{0.2}\,\mathsf{Cred}_j+{0.3}\,\mathsf{Fair}_j$
\EndFor
\State $V^{*}\gets\arg\max_{V_j\in\mathcal{C}_\kappa\setminus{\mathcal{U}_\kappa}}\mathcal{L}_j$ \Comment{\rev{$\mathcal{U}_\kappa$: validators that led in the last $W$ epochs}}
\State Emit \texttt{LeaderElected}$(V^{*},\mathcal{C}_\kappa,\kappa,\mathsf{seed}_\kappa)$
\State \Return $(V^{*},\mathcal{C}_\kappa)$
\end{algorithmic}
\end{algorithm}

\textbf{\rev{Attested} evaluation.} When a batch closes, $V^*$ evaluates its $M$ requests and commits
\begin{equation}
  R_{auth} = \mathsf{MerkleRoot}(\{z_i^{enc}\}_{i=1}^{M}).
  \label{eq:merkleroot}
\end{equation}
\rev{and proposes $R_{auth}$ to $\mathcal{SC}_{authresp}$. Evaluation of the public model on logged ciphertexts is deterministic. Each member therefore re-evaluates the batch, recomputes $R_{auth}$, and signs only a matching root. A wrong root collects at most $f$ signatures and is never finalized; the next leader re-proposes the batch. An optional proof mode accepts one ZKP per batch instead. Its on-chain check costs 223k gas, but proving CKKS evaluation costs an estimated 27 to 36 times the evaluation itself~\cite{zhou2025zhe}. We therefore use re-execution in all experiments (Supplementary Section~S-IV).}

\textbf{BFT consensus.} Each member $V_k$ reads $R_{auth}$ from $\mathcal{SC}_{authresp}$, re-evaluates, and sends $\sigma_k=\mathsf{BLS.Sign}(sk_k,R_{auth}\|\kappa\rev{\|b})$ to $V^*$, where $sk_k$ is its BLS key. $V^*$ aggregates at least $\theta_{bft}=2f+1$ shares into $\Sigma_\mathcal{C}$ and submits it with a bitmap $\mathbf{b}$ of signers. $\mathcal{SC}_{verify}$ checks, with $PK_S$ the aggregate public key of the signers,
\begin{equation}
  \mathsf{BLS.Verify}(PK_S,\; R_{auth}\|\kappa\rev{\|b},\; \Sigma_\mathcal{C})=1 \;\wedge\; |\mathbf{b}| \ge \theta_{bft}.
  \label{eq:blsverify}
\end{equation}
One transaction finalizes all $M$ requests of the batch. \rev{The leader chooses the bitmap, so absence from it affects only reputation.}

\textbf{Slashing.} Every validator stakes collateral. $\mathcal{SC}_{slash}$ recognizes \rev{five} faults, each provable from on-chain evidence: (i) an invalid VRF output; (ii) \rev{in proof mode,} an evaluation proof that fails; (iii) a training \rev{or aggregation} claim that fails its check; (iv) processing a request from a revoked DID; \rev{(v) double signing, i.e., signing two roots for the same batch $(\kappa,b)$ or two checkpoints for one epoch.} The contract then enforces
\begin{equation}
\begin{aligned}
  &\mathsf{stake}_j \leftarrow \mathsf{stake}_j - \lambda_s,\quad
  \mathsf{rep}_j \leftarrow \mathsf{rep}_j - \lambda_r,\\
  &\mathcal{B}_{\kappa+1} \leftarrow \mathcal{B}_{\kappa+1} \cup \{V_j\},
\end{aligned}
  \label{eq:slash}
\end{equation}
and bans $V_j$ for $\eta$ epochs. \rev{Bans follow only provable faults, so honest validators are never banned. An invalid decryption share is not slashable, because OpenFHE shares carry no proof of correctness; it only makes the batch result unusable.}

\subsection{Operational Workflow}
\label{sec:workflow}

\textbf{Phase~0 (registration).} \rev{The initial validators run the DKG for $(pk_{SC},sk_{SC})$; later validators receive shares at the next refresh.} The contracts are deployed and their bytecode hashes anchored. The CA verifies each device's TPM attestation, issues $\mathsf{Cert}_i$, $\mathsf{DID}_i$ and $\sigma_{vc_i}$, and registers them in $\mathcal{SC}_{id}$. Validators register with stake, a VRF key and a certificate. \rev{Unbonding takes at least $\eta+3$ epochs, so re-registering cannot reset a ban or a history.}

\textbf{Phase~1 (authentication).} (1)~The user and device authenticate each other through $\mathcal{SC}_{id}$ and a nonce. \rev{The user signs the request hash, which binds the claimed identity (later the training label) to the user's key.} (2)~The device encrypts $\vec f_i$, $\mathbf{e}_u$ and $m_i$, signs, and calls $\mathcal{SC}_{authreq}$. (3)~Independently of requests, $\mathcal{SC}_{committee}$ elects $(V^*,\mathcal{C}_\kappa)$ once per epoch. (4)~Requests accumulate into a batch that closes after $\Delta_{batch}$ or $M_{max}$; \rev{an open batch is force-closed at the epoch end.} (5)~$V^*$ evaluates the batch and proposes $R_{auth}$. (6)~The committee re-executes and certifies the root. (7)~\rev{The masked results are threshold-decrypted and posted with the certificate. Each device unmasks its score and decides locally. Altering a posted value would need a forged BLS quorum certificate. An offline device can read its result later if it kept its mask.} \rev{Clock tolerance, nonce storage and epoch-boundary rules are given in Supplementary Section~S-V.}

\textbf{Phase~2 (\rev{encrypted and attested} federated training).} Training runs on its own cadence, for example once every $T$ epochs. Each sidechain $s$ is one federated client with dataset $D_s$, made of the encrypted features and labels of its logged requests. \rev{Only the leader trains. It computes one full-batch gradient step of the public model under CKKS and packs the 2,110 gradient entries into one ciphertext (3.1\,MB). The committee re-executes this deterministic computation and signs the hash. A Byzantine leader can thus affect at most one round of one silo, and it never sees plaintext features or gradients. Re-execution shows that the update is correct for the committed data, but not that the data are clean (Section~\ref{sec:adversary}). Every sample must come from a logged request signed by the claimed user.} An aggregator adds the $N$ verified updates,
\begin{equation}
\Delta\Theta_{\mathrm{agg}} = \sum_{s=1}^{N} \alpha_s\,\Delta\Theta_s,
\qquad \sum_{s=1}^{N}\alpha_s = 1,\ \ \alpha_s \ge 0,
\label{eq:agg}
\end{equation}
with FedAvg weights $\alpha_s=|D_s|/|D|$. \rev{The committee threshold-decrypts only this sum, and server momentum is applied in plaintext.} $\mathcal{SC}_{model}$ (1)~verifies each sidechain certificate, (2)~cross-checks the gradient hashes, (3)~verifies the certificate on the aggregate, \rev{(4)~checks that validation accuracy does not drop by more than $\delta_{acc}$,} and (5)~anchors the model hash. \rev{A failure of (1)--(3) slashes the aggregator, while a failed accuracy gate only lowers its reputation.}

\textbf{Phase~3 (epoch anchoring).} At epoch close, \rev{the committee signs one checkpoint over the roots and certificates of all $B$ batches of the epoch}, and $\mathcal{SC}_{checkpoint}$ records
\begin{equation}
  \begin{aligned}
  \mathsf{CkptHash}_\kappa = H\bigl(\kappa \;\|\; &\rev{\mathsf{MerkleRoot}(R_{auth}^{\kappa,1},\dots,R_{auth}^{\kappa,B})}\\
  &\rev{\|\; H(\Sigma_{\kappa,1}\|\cdots\|\Sigma_{\kappa,B})}\bigr).
  \end{aligned}
  \label{eq:CkptHash}
\end{equation}
which seeds the next election (Eq.~\eqref{eq:seed}).

\subsection{Security Analysis}
\label{sec:adversary}

We use the Dolev--Yao model. For each claim we state whether it is assumed, formally established or empirical. The adversary controls the network and corrupts at most $t<n/3$ of the $n$ validators; $f=\lfloor(K-1)/3\rfloor$ is the committee bound. RLWE, VRFs, \rev{BLS signatures, ZKPs (proof mode),} hashes and signatures are assumed secure. \rev{We use four assumptions. (A1) is Assumption~\ref{asm:global-honesty} below. (A2) The adversary is static or slowly adaptive: its Byzantine set does not depend on the public multipliers or on honest VRF keys. (A3) VRF outputs are pseudorandom and the seed is unbiased. (A4) Bans are issued only for provable faults.}

Each identity is bound to a CA-issued certificate and a TPM-sealed key, so forging $k$ identities requires compromising the CA or extracting $k$ distinct TPM keys.
\begin{theorem}[Sybil Resistance]
\rev{Under non-extractable TPM keys and an honest CA at enrollment, a probabilistic polynomial-time adversary controlling $d$ physical devices holds at most $d$ validator identities and hence at most $d$ committee votes.} \rev{Whether a committee is compromised is governed by Eq.~\eqref{eq:committee-safety}.}
\end{theorem}

\textbf{Replay.} $\mathcal{SC}_{authreq}$ keeps a per-epoch nonce set and checks $t_\kappa$ against the block time, so duplicates and old requests are rejected.
\textbf{Evaluation forgery.} \rev{Honest members re-execute and sign only the correct root, so a forged root needs more than $f$ Byzantine members. A member that signs two roots for one batch is slashed. In proof mode, ZK soundness gives the same guarantee.}
\rev{\textbf{Model poisoning.} Attestation gives computational integrity. It stops fabricated or scaled gradients, substituted updates and manipulated aggregation, but not correct training on poisoned data. We add data provenance with label authentication, an optional update-norm bound, a validation-accuracy gate and reputation penalties. Section~\ref{sec:gradinv} shows which of these work.}
\rev{\textbf{Privacy.} Privacy rests on IND-CPA security of CKKS and the threshold key, not on CKKS noise. Features are never decrypted, individual updates stay encrypted, and only the aggregate model is decrypted. An adversary controlling the network and fewer than $\tau$ validators learns nothing beyond the masked outputs, except with probability bounded by the RLWE advantage plus $2^{-40}$ (mask) and $2^{-30}$ per decryption (flooding). The proof replaces ciphertexts by encryptions of zero and simulates corrupted shares by noise flooding. The claim does not cover $\tau$ or more colluding validators, a compromised device, or leakage from the published model when there are few sidechains.}

\textbf{Committee safety.}
\label{sec:committee-safety}
BFT safety needs $X\le f$ inside the committee, where $X$ is the number of Byzantine members. This does not follow from $t<n/3$.
\begin{assumption}[Global Honest Majority \rev{(A1)}]
\label{asm:global-honesty}
At most $t<n/3$ of the $n$ validators are Byzantine in any epoch. \rev{In addition, $K$ and $t/n$ are chosen so that $\Pr[X>f]$ (Eq.~\eqref{eq:committee-safety}, Table~\ref{tab:csafety}) is acceptable for the deployment.}
\end{assumption}
\rev{For uniform sampling, and for the weighted rule against a randomly placed Byzantine set, the failure probability is the exact hypergeometric tail}
\begin{equation}
  {\Pr[X>f] \;=\; \sum_{x=f+1}^{\min(K,t)} \frac{\binom{t}{x}\binom{n-t}{K-x}}{\binom{n}{K}} } .
  \label{eq:committee-safety}
\end{equation}
\rev{Chernoff-type bounds are too loose here: for $K=31$ and $t/n=0.30$ such a bound gives about $0.989$. Table~\ref{tab:csafety} gives exact values. For $n=1000$, a failure probability of $2^{-40}$ needs $K=103$, $319$, $562$ and $880$ at $t/n=0.10$, $0.20$, $0.25$ and $0.30$. Over $E$ epochs, the union bound gives at most $E\cdot\Pr[X>f]$. For the weighted rule we derive the exact distribution of $X$ (Supplementary Section~S-VI). It equals the uniform value for a randomly placed Byzantine set. A mobile, history-aware adversary, however, raises it to $0.990$ for $n=100$, $K=31$, $t=30$. Configuration~U is not affected. Bans only remove Byzantine validators, so the corrupted fraction of the eligible pool never exceeds $t/n$. The exact tails, the union bound, Theorem~1 and Propositions~1 and~2 below are formally established; rotation fairness is empirical (Section~\ref{sec:elecabl}).}

\begin{table}[ht]
\centering
\small
\renewcommand{\arraystretch}{1.15}
\caption{Exact committee failure probability $\Pr[X>f]$ under uniform sampling, with $K=3f+1$.}
\label{tab:csafety}
\setlength{\tabcolsep}{3pt}

\resizebox{\columnwidth}{!}{%
\begin{tabular}{@{}lcccc@{}}
\hline
 & $t/n{=}0.10$ & $0.20$ & $0.25$ & $0.30$ \\
\hline
$n{=}100,K{=}31$ & $0$ ($t\le f$) & $1.2\!\times\!10^{-2}$ & $8.7\!\times\!10^{-2}$ & $0.283$ \\
$n{=}1000,K{=}13$ & $6.1\!\times\!10^{-3}$ & $9.8\!\times\!10^{-2}$ & $0.205$ & $0.345$ \\
$n{=}1000,K{=}31$ & $9.0\!\times\!10^{-5}$ & $3.1\!\times\!10^{-2}$ & $0.125$ & $0.310$ \\
$n{=}1000,K{=}61$ & $6.0\!\times\!10^{-8}$ & $4.6\!\times\!10^{-3}$ & $5.8\!\times\!10^{-2}$ & $0.260$ \\
$n{=}1000,K{=}100$ & $1.6\!\times\!10^{-12}$ & $3.7\!\times\!10^{-4}$ & $2.1\!\times\!10^{-2}$ & $0.209$ \\
\hline
Min.\ $K$ for $\le 2^{-40}$ ($n{=}1000$) & $103$ & $319$ & $562$ & $880$ \\
\hline
\end{tabular}%
}
\end{table}

\textbf{BFT and incentives of slashing.} \rev{Let an honest validator earn $r$ per epoch, and let a deviation give a one-off gain $G$. A slashable fault is detected with probability $p\approx1$ and costs the stake $\lambda_s$, reputation worth $v\lambda_r$, and $\eta r$ of forgone rewards.}
\rev{\begin{proposition}[Unilateral deviation]
If all others follow the protocol, a rational validator prefers honest behavior if and only if $G < p\,(\lambda_s + v\lambda_r + \eta r)$.
\end{proposition}
\begin{proposition}[Collusion against safety]
Two conflicting quorum certificates for one batch share at least $f+1$ signers, each provably slashable under (v). A safety attack with total gain $G_{tot}$ is unprofitable if $G_{tot} < (f+1)\,p\,(\lambda_s + v\lambda_r + \eta r)$.
\end{proposition}}
\rev{When the conditions hold, honest participation is a strict Nash equilibrium (proofs in Supplementary Section~S-VI). Two quorums of size $2f+1$ in a committee of $3f+1$ intersect in at least $f+1$ members, which gives Proposition~2. For example, with $r=1$, $v=0.5$, $\lambda_r=20$, $\eta=100$, $K=31$ and a maximum attack value $G_{\max}=10{,}000$ tokens, a stake penalty $\lambda_s\ge800$ tokens suffices. Liveness faults are only partly attributable and are deterred by reputation. Irrational adversaries are covered only by the committee bound.}

\rev{\textbf{Mechanized verification.} We model encrypted submission, replay checking, masked decryption and result delivery in ProVerif~2.05. ProVerif proves secrecy of $\vec f_i$ and of the score, non-injective agreement on $(\mathsf{DID}_i,c_i,t_\kappa,\nu_i)$, and authenticity of the posted result. Injective agreement is not proved, because ProVerif tables are not atomic; on the chain the nonce lookup and write happen in one transaction. We therefore test replay rejection on the contracts (Section~\ref{sec:testbed}).}

\subsection{\rev{CA Trust Boundary, Key Rotation and Recovery}}
\label{sec:cabound}
\rev{The CA is trusted for enrollment only. Certificate, VC and revocation checks run on-chain without an online CA, and the integrity of outcomes rests on the quorum certificate over re-executed results. If the CA is unavailable, for example under denial of service (DoS), enrolled parties keep authenticating and only new enrollments stop. If $sk_{CA}$ leaks, rogue credentials can create Sybil identities, but features stay confidential because the CA holds no CKKS key; $pk_{CA}$ is then revoked and rotated through $\mathcal{SC}_{id}$. If $\tau$ or more validators collude, ciphertexts under $pk_{SC}$ become decryptable, which stake, rotation and key refresh limit. With one-hour epochs, shares are refreshed every $T_{ref}=24$ epochs (one day), and a new DKG rotates $pk_{SC}$ every $T_{rot}=720$ epochs (30 days) or on suspicion, with a grace window of two epochs. A threshold CA would remove the remaining single enrollment root and is future work. Table~\ref{tab:ca} summarizes the failure scenarios, and Supplementary Section~S-VII gives the recovery procedures.}

\begin{table*}[!t]
\centering
\footnotesize
\renewcommand{\arraystretch}{1.2}
\caption{CA failure scenarios, impact and mitigation.}
\label{tab:ca}

\resizebox{\textwidth}{!}{%
\begin{tabular}{p{2.6cm}p{5.6cm}p{8.3cm}}
\hline
\textbf{Scenario} & \textbf{Impact} & \textbf{Containment / mitigation} \\
\hline
CA unavailable (DoS) & Enrolled devices and validators keep authenticating (checks are on-chain); new enrollments are blocked. & Replicated or threshold CA for issuance. \\[2pt]

$sk_{CA}$ compromised & Rogue certificates/VCs enable Sybil identities; features stay confidential because the CA does not hold $sk_{SC}$. & Validator registration still requires stake; revoke and rotate $pk_{CA}$ through mainchain governance in $\mathcal{SC}_{id}$ and re-validate issued credentials; threshold issuance by several issuers. \\[2pt]

$sk_{SC}$ exposed ($\ge\tau$ validators collude or shares leak) & All ciphertexts under $pk_{SC}$ become decryptable. & Stake and slashing, committee rotation, periodic share refresh and key rotation to bound the exposed window. \\
\hline
\end{tabular}%
}
\end{table*}

\section{Implementation} \label{results}\label{subsec:Environment}

\rev{\textbf{Environment.} The Caliper benchmarks ran on a PC with an Intel Core i9-9880H (8 cores, 2.30\,GHz) and 16\,GB RAM. All learning experiments and the contract and gas measurements ran on a Linux machine with an Intel Xeon (2.10\,GHz), two virtual CPUs (vCPUs) and 7.8\,GB RAM. We used OpenFHE 1.3.1~\cite{albadawi2022openfhe}, Python 3.13 and Foundry 1.5.1.}

\textbf{Dataset.} We use the CMU Keystroke Dynamics Benchmark Dataset~\cite{killourhy2009}. Each of its 51 subjects typed the password \texttt{.tie5Roanl} 400 times in eight sessions, and each sample has 31 timing features. We frame closed-set identification over 10 subjects \rev{(s002 to s013)}, giving 4,000 balanced samples. Features are standardized, projected to 20 components by principal component analysis (PCA), expanded to 210 features by degree-2 interaction terms, and standardized again\rev{, all fitted on the training split}. \rev{We use stratified 75/25 splits with seeds 0 to 4 and report means and standard deviations. One-vs-rest CKKS training needs one encrypted classifier per user, so we also test larger sets (Table~\ref{tab:users}). With 50 rounds, accuracy falls from 91.8\% (10 users) to 72.1\% (51 users) in plaintext and to 71.7\% for the encrypted arithmetic. With 200 rounds, it reaches 80.2\% and 73.9\%. CKKS training was run on split~0 for 10, 20 and 30 users; the other entries use the exact plaintext emulation of the same arithmetic, and 51 users exceed the memory of the test machine under CKKS.}

\begin{table}[ht]
\centering
\caption{Accuracy (\%) versus number of enrolled users
(mean $\pm$ s.d. over five splits). FedAvg+HE: exact plaintext
emulation of the CKKS arithmetic; CKKS runs on split~0 for
10 to 30 users; 51 users not run under CKKS (memory).}
\label{tab:users}

\resizebox{\columnwidth}{!}{%
\begin{tabular}{@{}rrcccc@{}}
\hline
 & & \multicolumn{2}{c}{$R=50$}
   & \multicolumn{2}{c}{$R=200$} \\
\textbf{Users} & \textbf{Samples}
  & \textbf{Central.} & \textbf{FedAvg+HE}
  & \textbf{Central.} & \textbf{FedAvg+HE} \\
\hline
10 & 4,000  & $91.84\pm0.94$ & $91.94\pm1.34$ & $92.86\pm0.66$ & $91.80\pm1.13$ \\
20 & 8,000  & $86.84\pm0.83$ & $86.63\pm0.86$ & $89.38\pm0.53$ & $87.00\pm1.03$ \\
30 & 12,000 & $82.14\pm0.73$ & $81.84\pm0.70$ & $86.07\pm0.42$ & $82.13\pm0.65$ \\
51 & 20,400 & $72.13\pm0.43$ & $71.69\pm0.30$ & $80.17\pm0.59$ & $73.85\pm0.39$ \\
\hline
\end{tabular}%
}
\end{table}

\textbf{Model and encryption.} We use one-vs-rest logistic regression. The gradient $\frac{1}{N}\mathbf{X}^T(\hat{\mathbf{p}}-\mathbf{y})$ needs only additions and multiplications, so it can be computed on CKKS ciphertexts. The sigmoid is replaced by $\hat p=0.5+\mu z$ with \rev{$\mu=1/4$; 99\% of the trained logits lie in $[-3.0,2.8]$, where the difference from the sigmoid is at most 0.30}. Features are packed column-wise, and each gradient sum uses rotations and additions. \rev{Each client packs its 2,110 gradient entries (10 classes $\times$ 211 weights) into one ciphertext.} The training context uses ring dimension 32768, a 50-bit scale, a 60-bit first modulus and 128-bit security. \rev{It has depth 4, of which a round uses 3; every round starts from fresh ciphertexts because the aggregate is decrypted. A round takes 39\,s per sidechain in the 64-bit build and 245\,s in the 128-bit build needed by the decision path. Encrypting one request takes 0.41\,s on the x86 test machine; we did not measure single-board devices. Supplementary Section~S-VIII lists all CKKS settings.}

\textit{In Sections~\ref{results} and~\ref{analysis}, the symbols $K$, $M$, $N$ and $n$ have local meanings (classes, clients, samples and ring dimension) that differ from the protocol symbols.}

\textbf{Federated setup.} Five clients each hold the data of two users, \rev{a deliberately pathological partition with disjoint labels}. Each client is one sidechain. \rev{With one full-batch local step per round, the server aggregates with FedAvg~\cite{mcmahan2017communication} and server momentum~\cite{hsu2019fedavgm}. Here $M=5$ is the number of clients and $\mathbf{g}_c^{(k)}$ is the encrypted gradient sum of client $k$ for class $c$:}
\begin{equation}
\rev{\mathbf{g}_c^{(r)} = \sum_{k=1}^{M}\mathbf{g}_c^{(k)},\quad
\mathbf{v}_c^{(r+1)} = \beta\,\mathbf{v}_c^{(r)} + \mathbf{g}_c^{(r)},\quad
\mathbf{w}^{(r+1)}_{c} = \mathbf{w}^{(r)}_{c} - \gamma\,\mathbf{v}_c^{(r+1)}} ,
\label{eq:fedavg_weights}
\end{equation}
\rev{with $\gamma=0.07$, $\beta=0.9$ and 50 rounds. Only the sum is threshold-decrypted. One local step makes FedAvg equal to centralized full-batch training. On split~0, the CKKS run and its plaintext emulation give the same predictions on all 1,000 test samples (largest weight difference $3.7\times10^{-11}$).}

\rev{\textbf{Code availability.} The repository \url{https://github.com/swagatikasun/IoTAuth} contains the training and encrypted code, the nine contracts and tests, the gas and Caliper workloads, the election scripts, the ProVerif model, and the seeds and splits. Table~\ref{tab:hyper} lists the hyperparameters.}

\begin{table}[ht]
\centering
\small
\caption{Hyperparameters and reproducibility details}
\label{tab:hyper}

\resizebox{\columnwidth}{!}{%
\begin{tabular}{p{4.2cm}p{3.4cm}}
\hline
\textbf{Item} & \textbf{Value} \\
\hline
Subjects & s002--s013 (first 10) \\
Split & stratified 75/25, seeds 0--4 \\
Preprocessing & standardize $\rightarrow$ PCA (20) $\rightarrow$ degree-2 interaction terms (210) $\rightarrow$ standardize, fitted on training data \\
Classifier & one-vs-rest logistic regression with bias \\
Learning rate $\gamma$ & $0.07$ \\
Server momentum $\beta$ & $0.9$ \\
Local steps / clients & 1 (full batch) / 5 \\
Federated rounds $R$ & $50$ \\
Linear-sigmoid slope $\mu$ & $1/4$ \\
CKKS parameters & Table~S9 \\
\hline
\end{tabular}%
}
\end{table}

\section{Results and Analysis} \label{analysis}

\subsection{Accuracy of the Three Configurations}
\rev{With the same schedule, accuracy is $91.84\pm0.94\%$ for centralized training, the same for FedAvg, and $91.94\pm1.34\%$ for FedAvg with CKKS (FL+HE). The encrypted model differs only through the linear activation; its 0.10 percentage point (pp) higher mean is well inside the spread over splits. Precision is at most 0.08~pp from accuracy, and the lowest per-user recall is $84.0\pm3.5\%$ (plaintext) and $83.2\pm4.6\%$ (FL+HE). Federation costs no accuracy, and CKKS noise is negligible. Split~0 runs under CKKS, and the other splits use the exact plaintext emulation of the same arithmetic.} We use FedAvg because it needs only a weighted sum, which costs one scalar multiplication and additions under encryption. FedProx~\cite{li2020federated} and SCAFFOLD~\cite{karimireddy2020scaffold} need more ciphertext operations and state. Fig.~\ref{fig:lr_comparison} shows the three configurations. \rev{The confusion matrices are in Supplementary Fig.~S1.}

\begin{figure}[ht]
\centering
\includegraphics[width=0.45\textwidth]{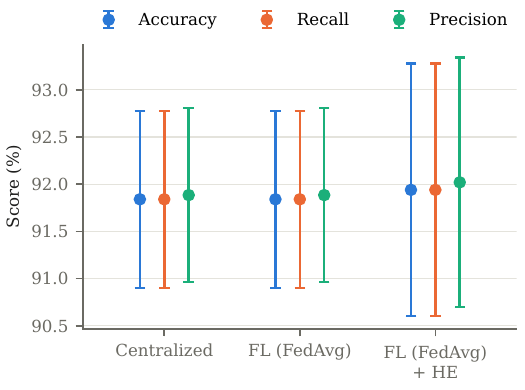}
\caption{Accuracy, recall, and precision of the logistic regression model
across the centralized, federated (FedAvg), and encrypted federated
(FedAvg+HE) configurations. \rev{Mean $\pm$ standard deviation over five random splits.}}
\label{fig:lr_comparison}
\end{figure}

\subsection{Authentication Metrics}
\label{sec:farfrr}
\begin{figure}[ht]
\centering
\includegraphics[width=0.45\textwidth]{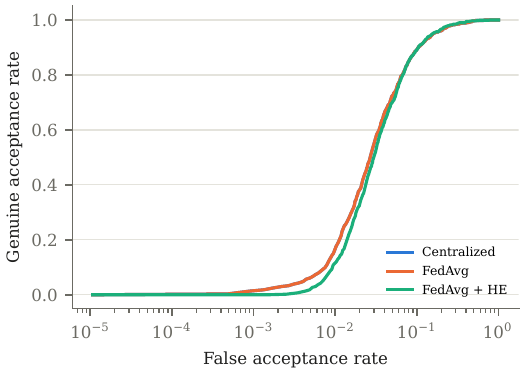}
\caption{{ROC curves of the three configurations (split~0, all impostors). The centralized and FedAvg curves coincide.}}
\label{fig:roc}
\end{figure}

\rev{Closed-set accuracy does not measure verification. We use the one-vs-rest score of the claimed user. Genuine attempts are a subject's held-out repetitions. Known impostors are the other enrolled subjects, and unseen impostors are the 41 subjects not used in training (20 for calibration, 21 for testing). The best detector of Killourhy and Maxion reaches a per-subject EER of 9.6\%~\cite{killourhy2009}, but with one detector per subject and a different protocol. Most errors come from unseen users (Table~\ref{tab:verif}): the equal error rate (EER) is 4.4\% against enrolled impostors and 11.8\% against unseen ones. At strict points the model is weak (false rejection rate, FRR, of 95\% at FAR 1\%), so keystroke timing alone is not enough for single-factor authentication. In the risk-based setting, this is acceptable only because the High level triggers another challenge. The thresholds at FAR 1\%, 5\% and 20\% give FAR 0.68\%, 4.82\% and 19.62\% on the test users. Of the genuine attempts, 54.5\% are granted and 4.8\% denied, while 81.9\% of impostor attempts are denied (Table~\ref{tab:risk}; receiver operating characteristic (ROC) curves in Fig.~\ref{fig:roc}). With stricter targets (0.1\%, 1\%, 10\%), 82.5\% of genuine attempts would be challenged and 16.4\% denied.}

\begin{table*}[!t]
\centering
\scriptsize
\caption{Verification metrics (\%, mean $\pm$ s.d.\ over five splits). EER for all impostors, per subject, known (enrolled) impostors and unseen impostors; FRR at fixed FAR.}
\label{tab:verif}

\resizebox{\textwidth}{!}{%
\begin{tabular}{@{}lcccccc@{}}
\hline
\textbf{Model} & \textbf{EER (all)} & \textbf{EER per subject} & \textbf{EER known} & \textbf{EER unseen} & \textbf{FRR@FAR=1\%} & \textbf{FRR@FAR=0.1\%} \\
\hline
Centralized & $10.53{\pm}0.51$ & $10.12{\pm}0.68$ & $4.55{\pm}0.48$ & $11.23{\pm}0.57$ & $90.0{\pm}4.4$ & $99.3{\pm}0.7$ \\
FedAvg & $10.53{\pm}0.51$ & $10.12{\pm}0.68$ & $4.55{\pm}0.48$ & $11.23{\pm}0.57$ & $90.0{\pm}4.4$ & $99.3{\pm}0.7$ \\
FedAvg + CKKS (linear sigmoid) & $11.21{\pm}0.68$ & $10.50{\pm}0.68$ & $4.43{\pm}0.51$ & $11.80{\pm}0.73$ & $95.0{\pm}3.8$ & $100.0{\pm}0.0$ \\
\hline
\end{tabular}%
}
\end{table*}

\begin{table}[ht]
\centering
\scriptsize
\caption{Risk levels, access decisions and distribution of attempts (FedAvg+CKKS; thresholds at FAR 1/5/20\% on the calibration users; impostors are the other enrolled users and the 21 unseen test users; mean $\pm$ s.d.\ over five splits).}
\label{tab:risk}

\resizebox{\columnwidth}{!}{%
\begin{tabular}{@{}lllcc@{}}
\hline
\textbf{Level} & \textbf{Condition} & \textbf{Decision} & \textbf{\% genuine} & \textbf{\% impostor} \\
\hline
Low & $s\ge\vartheta_1$ & grant & $1.1\pm0.5$ & $0.6\pm0.2$ \\
Medium & $\vartheta_2\le s<\vartheta_1$ & grant (logged) & $53.4\pm7.4$ & $3.8\pm1.1$ \\
High & $\vartheta_3\le s<\vartheta_2$ & additional challenge & $40.7\pm7.5$ & $13.7\pm0.4$ \\
Critical & $s<\vartheta_3$ & deny & $4.8\pm0.9$ & $81.9\pm1.3$ \\
\hline
\end{tabular}%
}
\end{table}

\subsection{Request Submission Throughput}
\label{subsec:sidechain}
\begin{figure}[!htbp]
\centering

\subfloat[Transaction Throughput (TPS)]{\label{fig_caliper_tps}%
\resizebox{0.24\textwidth}{!}{%
\includegraphics{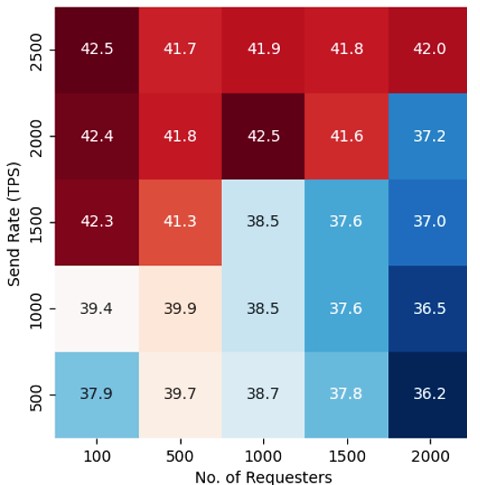} 
}%

}\hfill
\subfloat[Average Latency (s)]{\label{fig_caliper_latency}%

\resizebox{0.233\textwidth}{!}{%
\includegraphics{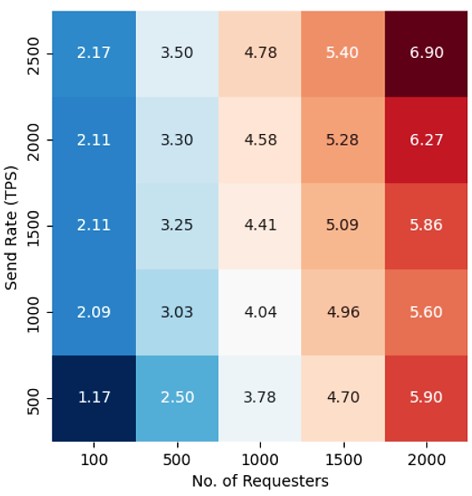}
}
}%

\caption{Benchmark Results of \textit{submitRequest()} Operation}
\label{fig_caliper1}
\end{figure}

We benchmarked $\mathcal{SC}_{authreq}$ on Ethereum with Hyperledger Caliper. For a single requester, write latency stays near zero up to 35~TPS and throughput settles at about 45~TPS \rev{(Supplementary Fig.~S2)}. In Fig.~\ref{fig_caliper1}, the send rate varies from 500 to 2500~TPS and the number of requesters from 100 to 2000. Throughput ranges from 36.2 to 42.5~TPS. It rises with the send rate and falls with concurrency, from 40.9~TPS at 100 requesters to 37.8~TPS at 2000. Latency grows mainly with concurrency, from 1.2--2.2\,s at 100 requesters to 5.6--6.9\,s at 2000. \rev{These figures cover request submission on one sidechain only; the other stages follow below.} \revtwo{We keep this distinction explicit throughout the paper. The 36.2 to 42.5~TPS is the request-submission rate of a single sidechain, not the end-to-end authentication throughput. The end-to-end rate of a sidechain is limited by encrypted evaluation to about 0.5 requests per second on two vCPUs (Section~\ref{sec:scaling}). All numbers were obtained on single machines, so inter-validator network latency and multi-machine scaling are not captured (Section~\ref{conclusion}).}

\rev{\subsection{Integrated Testbed and End-to-End Cost}
\label{sec:testbed}
\label{sec:e2e}
We implemented the nine contracts in Solidity and run them on a local Anvil chain with Prague rules, so BLS12-381 operations use the precompiles of Ethereum Improvement Proposal (EIP) 2537~\cite{eip2537}. We use $n=3K$ validators for $K\in\{4,7,13,31\}$. The testbed runs registration, VRF submission, election, signed requests, root proposal, BLS certification, posting of masked results and anchoring. The CKKS stages are measured with OpenFHE on the same machine. We inject seven faults: a replayed request, a stale timestamp, a revoked DID, an invalid VRF output, an invalid proof (proof mode), double signing, and a batch finalized after a device was revoked. The three invalid requests are rejected, and in the other four cases the responsible validator is slashed and banned. Network latency between validators is not measured, because all run on one machine.

Table~\ref{tab:e2e} breaks down one round. Encrypted evaluation dominates: 1.97\,s per request with the deployed parameters and 0.39\,s with the 64-bit set. BLS signing, aggregation and verification take under 2\,ms, and one partial decryption takes 15 to 17\,ms. Decryption was measured with OpenFHE $n$-out-of-$n$ multiparty decryption; $\tau$-out-of-$n$ was not benchmarked separately. Re-execution adds one evaluation time per batch, since members work in parallel. A batch costs three transactions with 0.70\,M gas for $K=7$ and $M=10$, and each request adds 150k gas. One request thus costs about 220k gas at $M=10$ and 158k at $M=100$. Certificate checks grow linearly with $K$ (276k to 615k gas from $K=4$ to $31$) because each member's key is loaded; caching the aggregate key would remove this. A proof per batch would multiply the evaluation time by 27 to 36. Table~\ref{tab:gas} gives the gas of every function, and Supplementary Table~S11 gives the proof-mode cost. The training cost in Table~\ref{tab:e2e} excludes converting request ciphertexts into the training layout. A request is 12.6\,MB of ciphertext, against 1.7\,KB in plaintext, and microcontroller-class devices need an encrypting gateway.}

\revtwo{\textbf{Ciphertext lifecycle and pruning.} Only the 32-byte hash $H(c_i)$ and the nonce are written on-chain, so chain growth is 32 bytes per request and is independent of the ciphertext size. The 12.6\,MB ciphertext is stored off-chain and is transient. It is needed only until its batch is evaluated, decrypted and checkpointed, and, if the domain trains on behavioral data, until the sample has been used in the next training round. After that, the request ciphertext is pruned, and only the masked result, the quorum certificate and the on-chain hash are retained for audit. We therefore keep request ciphertexts for a bounded retention window $T_{keep}$, set to one training cadence, and drop them afterward. Steady-state off-chain storage per sidechain is then about (requests within $T_{keep}$) $\times$ 12.6\,MB, not a store that grows without bound. On the device, a request ciphertext is deleted right after submission. Two further reductions apply: the 64-bit parameter set lowers a request to 9.4\,MB where the mask headroom is not needed, and a domain that does not train on a sample can prune its ciphertext as soon as the batch is decrypted. An encrypting gateway can also batch and compress ciphertexts for constrained endpoints. We treat this lifecycle as a deployment constraint on node density and leave ciphertext-size reduction through smaller rings or transciphering to future work.}

\begin{table}[ht]
\centering
\scriptsize
\caption{End-to-end latency and cost breakdown (two-vCPU Xeon; times for the deployed 128-bit parameter set unless marked 64-bit; \texttt{submitRequest} latency from the Caliper runs of Section~\ref{subsec:sidechain} on the PC of Section~\ref{subsec:Environment}; gas for $K=7$, $M=10$).}
\label{tab:e2e}
\setlength{\tabcolsep}{3pt}

\resizebox{\columnwidth}{!}{%
\begin{tabular}{@{}p{1.8cm}p{1.3cm}p{2.0cm}p{1.3cm}r@{}}
\hline
\textbf{Stage} & \textbf{Where} & \textbf{Time} & \textbf{Comm.} & \textbf{Gas} \\
\hline
CKKS encryption & device & 0.41\,s/req., 3 ct (83\,ms, 64-bit) & 4.2\,MB/ct (3.1\,MB, 64-bit) & -- \\
\texttt{submitRequest()} & $\mathcal{SC}_{authreq}$ & 1.2--6.9\,s (Caliper) & 32\,B hash & 150k \\
Batch wait & leader & $\le\Delta_{batch}$ & -- & -- \\
Batched CKKS eval. & leader & 1.97\,s/req.\ (0.39\,s, 64-bit) & 2.1\,MB result & -- \\
Re-execution & committee & as eval., in parallel & -- & -- \\
Root proposal & $\mathcal{SC}_{authresp}$ & 1 tx & 32\,B & 85k \\
BLS share + aggregation & committee & 0.3--0.5\,ms; $<$0.3\,ms & 96\,B/share & -- \\
Certificate check & $\mathcal{SC}_{verify}$ & 1.2--1.8\,ms off-chain & -- & 313k \\
Threshold decryption & committee & 15--17\,ms each; fusion 18--23\,ms & 0.79\,MB/share & -- \\
Result posting & $\mathcal{SC}_{authresp}$ & 1 tx & 32\,B/value & 304k \\
Epoch anchoring & $\mathcal{SC}_{checkpoint}$ & 1 tx/epoch & -- & 321k \\
Slashing (fault case) & $\mathcal{SC}_{slash}$ & 1 tx & -- & 377k \\
Training round & leader/$\mathcal{SC}_{score}$ & 245\,s (depth 4, $\log_2Q{=}260$; 39\,s, 64-bit)/sidechain & 3.1\,MB (1.57\,MB, 64-bit) & 641k \\
\hline
\textbf{Per batch ($M{=}10$)} & & $\approx 39.5$\,s ($8.3$\,s, 64-bit) + wait + 3 tx & & 702k \\
\textbf{Per request ($M{=}10$)} & & & & 220k \\
\hline
\end{tabular}%
}
\end{table}

\begin{table}[ht]
\centering
\scriptsize
\caption{Gas per transaction on a local chain (Prague rules; includes the 21{,}000 base cost and calldata; $M=10$ unless stated).}
\label{tab:gas}

\resizebox{\columnwidth}{!}{%
\begin{tabular}{@{}llrr@{}}
\hline
\textbf{Contract} & \textbf{Function} & \textbf{$K{=}4$} & \textbf{$K{=}31$} \\
\hline
$\mathcal{SC}_{id}$ & register / revoke & 116k / 31k & 116k / 31k \\
$\mathcal{SC}_{committee}$ & register (stake + BLS key) & 245k & 244k \\
$\mathcal{SC}_{committee}$ & submitVrf (per validator) & 240k & 331k \\
$\mathcal{SC}_{committee}$ & finalizeElection & 307k & 1{,}829k \\
$\mathcal{SC}_{authreq}$ & \texttt{submitRequest} & 150k & 150k \\
$\mathcal{SC}_{authresp}$ & root proposal (attestation) & 85k & 85k \\
$\mathcal{SC}_{verify}$ & BLS verification + bitmap & 276k & 615k \\
$\mathcal{SC}_{authresp}$ & postResults, $M{=}10$ / $100$ & 266k / 325k & 606k / 664k \\
$\mathcal{SC}_{score}$ & commitScores & 462k & 2{,}071k \\
$\mathcal{SC}_{checkpoint}$ & anchoring (2 batches) & 282k & 753k \\
$\mathcal{SC}_{slash}$ & double-sign penalty & 377k & 377k \\
$\mathcal{SC}_{authresp}$ & invalid proof + slashing & 393k & -- \\
(library) & Groth16 verification & 223k & 223k \\
\hline
\end{tabular}%
}
\end{table}

\rev{\subsection{Batch Size, Committee Size and Scalability}
\label{sec:scaling}
Scalability is horizontal: each domain has its own sidechain, and the mainchain sees one checkpoint per epoch per sidechain. Per-request latency is
\[
L(M) = \min\!\Bigl(\Delta_{batch},\tfrac{M}{\lambda}\Bigr) + T_{eval}(M) + T_{zkp}(M) + T_{bft} + T_{ver},
\]
where $\lambda$ is the arrival rate, $T_{bft}$ and $T_{ver}$ are the consensus and on-chain verification times, and $M\le M_{max}$. In attestation mode, $T_{zkp}(M)$ is the re-execution time, which equals $T_{eval}(M)$. A larger $M$ amortizes consensus, decryption fusion and the batch transactions: fixed gas per request drops from 70k at $M=10$ to 7.6k at $M=100$. Evaluation, however, is linear in $M$: with the 64-bit set it takes 4.1, 19.3, 38.7 and 191.6\,s per batch for $M=10$, 50, 100 and 500, and about five times more with the deployed set. Small batches therefore give the lowest latency. On two vCPUs, a leader sustains about 0.5 requests per second with the deployed parameters (2.6 with the 64-bit set), and a 16-core leader would sustain about 4 (an estimate, since evaluation parallelizes over cores). This is below the 36 to 42~TPS of submission, so evaluation is the bottleneck. BLS and partial-decryption times do not change with $K$, and decryption fusion grows from 18\,ms to 23\,ms between $K=4$ and $31$. The sustainable rate is $\lambda^*(M)=M/\max_s T_s(M)$ over pipeline stages $s$; above it, the queue before the slowest stage grows linearly. We did not run open-loop overload experiments, measure memory use, or run several sidechains on separate machines.}

\revtwo{\textbf{Evaluation latency in context.} The 1.97\,s is the leader-side evaluation time of one request on two vCPUs with the 128-bit decision set, not a network round trip. The device itself only encrypts, which takes 0.41\,s with this set and 83\,ms with the 64-bit set, so it does not pay the evaluation cost. Three points keep this cost practical. First, evaluation is data-parallel over cores and over the requests of a batch, so a 16-core leader is estimated to sustain about four requests per second, and additional sidechains raise the aggregate throughput in parallel. Second, the 64-bit set evaluates in 0.39\,s where the 43-bit mask headroom is not required. Third, risk-based authentication runs at session establishment or periodically, not on every packet, so a one-to-two-second decision is acceptable, and the device can act on its last cached risk level while a fresh encrypted score is computed in the background. For a hard real-time path, an operator can add a lightweight plaintext classifier on the device for the immediate decision and use the encrypted score for deferred verification. We report the 128-bit cost as the conservative deployed value.}

\rev{\subsection{Data Heterogeneity and Sigmoid Approximation}
\label{sec:noniid}
\label{sec:sigmoidabl}
We compare independent and identically distributed (IID), Dirichlet ($\alpha_D\in\{0.1,0.5,1.0\}$) and our two-users-per-client partitions in plaintext. With one local step, FedAvg equals centralized training for every partition. With 5 or 20 local steps, all partitions stay within 0.2~pp, and FedProx and SCAFFOLD change accuracy by at most 0.4~pp, and the minimum per-user recall stays between 84.0\% and 86.2\% in every setting. Five local steps would gain about 1.1~pp. The effect is small because the model is convex; strongly non-IID data with non-convex models may need FedProx or SCAFFOLD. Degree-3 least-squares and minimax sigmoid approximations diverge without clipping, which CKKS cannot apply, because trained logits leave the fitting interval (both runs in plaintext). With clipping, they stay within 0.7~pp of the exact sigmoid. A one-hidden-layer multilayer perceptron (MLP) with square activation reaches $91.20\pm0.76\%$ in plaintext federated training, and its encrypted inference matches plaintext on all test samples of split~0 (16\,ms per sample). Supplementary Tables~S12 and~S13 give the details.}

\rev{\subsection{Election Ablation}
\label{sec:elecabl}
We simulate 6000 epochs and compare the weighted election with a static committee, merit-only top-$K$ and uniform VRF sampling. We use a randomly placed Byzantine set and a mobile adversary that re-targets the $t$ validators most likely to be selected next (Table~\ref{tab:elec}). Static and merit-only committees are captured with certainty. The rest multipliers remove committee overlap and keep the uniform failure probability against a random adversary, but the mobile adversary raises it to 0.997 in simulation (0.990 exact at steady-state class sizes, Section~\ref{sec:adversary}). The exposure remains for $K=13$ (0.339 to 0.858 at $t/n=0.3$) and $K=61$ (0.163 to 0.993), and softened multipliers only lower it (0.553 with a two-level schedule that gives the previous committee $\rho_{prev}=0.8$). Configuration~U removes it. At the leader level, a 4000-epoch simulation over five seeds gives the cap results of Section~\ref{sub:vrf}. Drawing the leader with probability proportional to $\mathcal{L}_j$ behaves almost like a uniform draw. Supplementary Tables~S14 and~S15 give all variants.}

\begin{table}[ht]
\centering
\scriptsize
\caption{Election ablation (simulation, 6000 epochs). $n{=}100$, $K{=}31$, $f{=}10$, $t{=}30$ (top) and $n{=}200$, $K{=}31$, $t{=}60$ (bottom). Leader drawn at random in this simulation; the adopted merit-and-cap leader rule gives a maximum share of 0.019 (Table~S15).}
\label{tab:elec}
\setlength{\tabcolsep}{3pt}

\resizebox{\columnwidth}{!}{%
\begin{tabular}{@{}lcccc@{}}
\hline
\textbf{Rule} & \textbf{$\Pr[X>f]$} & \textbf{$\Pr[X>f]$} & \textbf{Overlap} & \textbf{Max leader} \\
 & \textbf{random adv.} & \textbf{mobile adv.} & & \textbf{share} \\
\hline
Static committee & -- & $1.00$ & $1.00$ & $0.036$ \\
Merit-only top-$K$ & -- & $1.00$ & $0.96$--$0.98$ & $0.036$ \\
Uniform VRF & $0.284$ & $0.278$ & $0.31$ & $0.013$ \\
VRF + rest (ours) & $0.278$ & $0.997$ & $0.00$ & $0.013$ \\
\hline
Uniform VRF ($n{=}200$) & $0.306$ & $0.295$ & $0.15$ & $0.008$ \\
VRF + rest ($n{=}200$) & $0.304$ & $0.985$ & $0.00$ & $0.008$ \\
\hline
\end{tabular}%
}
\end{table}

\rev{\subsection{Comparison with Baselines}
\label{sec:baselines}
FedSC, SATI, IIoTAnomaly and Bubbles of Trust do not perform keystroke-based risk inference, so we compare baselines on the same data and hardware (Table~\ref{tab:baselines}). The learning baselines are centralized training, plaintext FedAvg, DP-FedAvg~\cite{abadi2016dp} (per-sample clipping $C=5$, R\'enyi-DP accounting~\cite{mironov2017rdp}, $\delta=10^{-5}$) and a plaintext federated RBA in the style of F-RBA~\cite{fereidouni2024f}. Two system variants remove IoTAuth mechanisms: a static committee with plaintext gradients (the principle of FedSC, SATI and IIoTAnomaly) and a single chain without sidechains (the principle of Bubbles of Trust). IoTAuth matches plaintext federated RBA in accuracy and pays with communication (3.1\,MB instead of 16.9\,KB per round). DP-FedAvg keeps plaintext communication but loses 3.7, 6.7 and 34.4~pp at $\varepsilon=8$, 4 and 1, and it does not hide the update from the aggregator.}

\begin{table}[ht]
\centering
\scriptsize
\caption{Comparison with baselines under identical conditions (accuracy and EER in \%, five splits; communication per client and round). $^\dagger$Same request-submission path as IoTAuth, so the per-sidechain rate of Fig.~\ref{fig_caliper1} applies; the static committee changes only election security (Table~\ref{tab:elec}). $^\ddagger$One chain serves all domains, so the same rate is shared by all domains instead of being available to each domain. $^\ast$Request submission only; one batch of $M=10$ adds about 39.5\,s (Table~\ref{tab:e2e}), and the end-to-end rate of one sidechain is limited by encrypted evaluation to about 0.5 requests per second on two vCPUs (Section~\ref{sec:scaling}). $^\S$Deployed 128-bit parameters; 1.57\,MB with the 64-bit set.}
\label{tab:baselines}
\setlength{\tabcolsep}{2pt}

\resizebox{\columnwidth}{!}{%
\begin{tabular}{@{}>{\raggedright\arraybackslash}p{2.2cm}ccccc@{}}
\hline
\textbf{System} & \textbf{TPS} & \textbf{Latency} & \textbf{Acc.} & \textbf{EER} & \textbf{Comm.} \\
\hline
\leavevmode\rev{Static committee, plaintext FL} & \leavevmode\rev{36.2--42.5$^\dagger$} & \leavevmode\rev{1.2--6.9\,s$^\dagger$} & $91.84$ & $10.53$ & 16.9\,KB \\
\leavevmode\rev{Single chain, no sidechain} & \leavevmode\rev{36.2--42.5$^\ddagger$} & \leavevmode\rev{1.2--6.9\,s$^\ddagger$} & -- & -- & -- \\
\leavevmode\rev{Centralized RBA} & -- & -- & $91.84\pm0.94$ & $10.53\pm0.51$ & raw data \\
Plaintext federated RBA & -- & -- & $91.84\pm0.94$ & $10.53\pm0.51$ & 16.9\,KB \\
DP-FedAvg, $\varepsilon=8$ & -- & -- & $88.16\pm1.21$ & -- & 16.9\,KB \\
DP-FedAvg, $\varepsilon=4$ & -- & -- & $85.10\pm1.51$ & -- & 16.9\,KB \\
DP-FedAvg, $\varepsilon=1$ & -- & -- & $57.44\pm1.75$ & -- & 16.9\,KB \\
IoTAuth (ours) & 36.2--42.5$^\ast$ & 1.2--6.9\,s$^\ast$ & $91.94\pm1.34$ & $11.21\pm0.68$ & 3.1\,MB$^\S$ \\
\hline
\end{tabular}%
}
\end{table}

\rev{\subsection{Poisoning and Gradient Inversion}
\label{sec:gradinv}
One of five clients trains correctly on poisoned data, so its update passes re-execution. We test label flipping and a backdoor that shifts the timing features of samples labeled as a victim on another sidechain (Table~\ref{tab:poison}). Attestation alone stops neither: a 10\% backdoor makes 98\% of the attacker's triggered attempts pass as the victim (attack success rate, ASR, in Table~\ref{tab:poison}). Provenance with label authentication stops both cross-identity attacks, because a training label is the claimed user of a request signed by that user. The attacker can then only relabel users of its own domain (4.6~pp loss at 40\%). Norm clipping helps little, and the accuracy gate misses the backdoor while rejecting the whole aggregate at high rates. A stealthy backdoor inside one domain may still pass.

For logistic regression, a single-sample gradient $(\hat p-y)\mathbf{x}$ reveals the features exactly (correlation 1.000). For batches of 8 and 32, an optimization attack in the style of iDLG~\cite{zhao2020idlg} with known labels reaches correlations of 0.32--0.34 and 0.19--0.23. An adversary holding only CKKS ciphertexts does no better than guessing (0.002 to 0.11). In IoTAuth no single-client update is decrypted, and an adversary needs $\tau$ key shares to mount the plaintext attack. A component ablation and a claims-to-evidence table are given in Supplementary Tables~S16 and~S17.}

\begin{table}[ht]
\centering
\scriptsize
\caption{Poisoning by one of five clients (mean over five splits). Accuracy drop in pp; ASR and victim FAR in \%.}
\label{tab:poison}

\resizebox{\columnwidth}{!}{%
\begin{tabular}{@{}llccc@{}}
\hline
\textbf{Attack} & \textbf{Defense} & \textbf{Acc.\ drop} & \textbf{ASR} & \textbf{Victim FAR} \\
\hline
Label flip 10\% & attestation only & 0.58 & 2.5 & 0.0 \\
 & provenance & 0.34 & 0.9 & 0.0 \\
Label flip 40\% & attestation only & 6.68 & 28.3 & 0.0 \\
 & norm clipping & 6.68 & 28.3 & 0.0 \\
 & accuracy gate & 6.62 & 28.4 & 0.0 \\
 & provenance / all & 4.56 / 4.64 & 1.4 & 0.0 \\
Backdoor 10\% & attestation only & 0.02 & 98.4 & 94.3 \\
 & norm clipping & $-0.04$ & 96.7 & 83.4 \\
 & accuracy gate & 0.32 & 99.8 & 98.0 \\
 & provenance / all & 0.08 / 0.10 & 0.0 & 0.0 \\
Backdoor 40\% & attestation only & 2.64 & 100.0 & 100.0 \\
 & accuracy gate & 16.02 & 80.0 & 80.0 \\
 & provenance / all & 2.90 / 0.42 & 0.0 & 0.0 \\
\hline
\end{tabular}%
}
\end{table}

\section{Conclusion} \label{conclusion}
This paper presented IoTAuth, a three-layer blockchain-enabled federated authentication framework that \rev{addresses} the IoT Authentication Trilemma. CKKS encryption keeps behavioral features hidden, \rev{and masked threshold decryption gives the access decision without any single party holding the key}. A two-phase VRF and merit election makes committees unpredictable \rev{under a static or slowly adaptive adversary}. \rev{Committee re-execution, one BLS certificate per batch} and on-chain slashing make validators accountable \rev{for provable faults}. DIDs and VCs give Sybil-resistant identity \rev{with no CA on the runtime path}. \rev{On the CMU keystroke dataset, encrypted federated training reached the accuracy of centralized training (91.94\% versus 91.84\%) with a verification EER of 11.2\%. Request submission reached 36.2 to 42.5~TPS per sidechain, and encrypted evaluation (1.97\,s per request on two vCPUs) is the throughput limit.}

\rev{The work has limits. The weighted committee assumes a static or slowly adaptive adversary, which configuration~U avoids. Attestation does not stop poisoned data, and only label authentication stops cross-identity poisoning. Ciphertext-level proofs are too costly today. Each request is 12.6\,MB, and CKKS is costly on constrained devices. \revtwo{A faulty threshold-decryption share is detected and excluded by robust reconstruction. On-chain attribution is available through the optional verifiable-decryption proof.} The decision path needs a 128-bit OpenFHE build and gives 30-bit flooding security per decryption. With all 51 subjects and the same 50-round budget, accuracy falls to 71.7\%, keystroke timing has a high FRR at low FAR, and all experiments ran on single machines.} Future work will study lightweight encrypted neural models, Byzantine-resilient aggregation, \rev{a threshold CA, batched request submission} and large heterogeneous deployments with intermittent connectivity.

\bibliographystyle{IEEEtran}
\bibliography{references}

@article{wiefling2022pump,
  title={Pump up password security! Evaluating and enhancing risk-based authentication on a real-world large-scale online service},
  author={Wiefling, Stephan and J{\o}rgensen, Paul Ren{\'e} and Thunem, Sigurd and Iacono, Luigi Lo},
  journal={ACM Transactions on Privacy and Security},
  volume={26},
  number={1},
  pages={1--36},
  year={2022},
  publisher={ACM New York, NY}
}

@article{li2020federated,
  title={Federated optimization in heterogeneous networks},
  author={Li, Tian and Sahu, Anit Kumar and Zaheer, Manzil and Sanjabi, Maziar and Talwalkar, Ameet and Smith, Virginia},
  journal={Proceedings of Machine learning and systems},
  volume={2},
  pages={429--450},
  year={2020}
}

@inproceedings{karimireddy2020scaffold,
  title={Scaffold: Stochastic controlled averaging for federated learning},
  author={Karimireddy, Sai Praneeth and Kale, Satyen and Mohri, Mehryar and Reddi, Sashank and Stich, Sebastian and Suresh, Ananda Theertha},
  booktitle={International conference on machine learning},
  pages={5132--5143},
  year={2020},
  organization={PMLR}
}

@mastersthesis{fereidouni2024enhancing,
  author  = {Fereidouni, Hamidreza},
  title   = {Enhancing Risk-Based Authentication with Federated Learning: Introducing the F-RBA Framework},
  school  = {Université de Montréal},
  address = {Montréal, Canada},
  year    = {2024},
  month   = dec
}

@inproceedings{mcmahan2017communication,
  title={Communication-efficient learning of deep networks from decentralized data},
  author={McMahan, Brendan and Moore, Eider and Ramage, Daniel and Hampson, Seth and y Arcas, Blaise Aguera},
  booktitle={Artificial intelligence and statistics},
  pages={1273--1282},
  year={2017},
  organization={Pmlr}
}

@inproceedings{killourhy2009,
  author    = {Kevin S. Killourhy and Roy A. Maxion},
  title     = {Comparing Anomaly Detectors for Keystroke Dynamics},
  booktitle = {Proceedings of the 39th Annual International Conference 
               on Dependable Systems and Networks (DSN-2009)},
  pages     = {125--134},
  address   = {Estoril, Lisbon, Portugal},
  month     = {June 29--July 2},
  year      = {2009},
  publisher = {IEEE Computer Society Press},
}

@article{buriro2021risk,
  title={Risk-driven behavioral biometric-based one-shot-cum-continuous user authentication scheme},
  author={Buriro, Attaullah and Gupta, Sandeep and Yautsiukhin, Artsiom and Crispo, Bruno},
  journal={Journal of Signal Processing Systems},
  volume={93},
  number={9},
  pages={989--1006},
  year={2021},
  publisher={Springer}
}

@article{fereidouni2024f,
  title={F-RBA: A Federated Learning-based Framework for Risk-based Authentication},
  author={Fereidouni, Hamidreza and Hafid, Abdelhakim Senhaji and Makrakis, Dimitrios and Baseri, Yaser},
  journal={arXiv preprint arXiv:2412.12324},
  year={2024}
}

@article{cirani2014iot,
  title={Iot-oas: An oauth-based authorization service architecture for secure services in iot scenarios},
  author={Cirani, Simone and Picone, Marco and Gonizzi, Pietro and Veltri, Luca and Ferrari, Gianluigi},
  journal={IEEE sensors journal},
  volume={15},
  number={2},
  pages={1224--1234},
  year={2014},
  publisher={IEEE}
}

@article{zhou2022method,
  title={A method of lightweight flexible terminal device authentication in the power internet of things},
  author={Zhou, Xiaoming and Hu, Bo and Li, Guangao and Wang, Lei and Wang, Gang and Gao, Weiqi and Liu, Yang and Liu, Wei and Zhou, Zhenliu},
  journal={Journal of Computational Methods in Science and Engineering},
  volume={22},
  number={3},
  pages={791--800},
  year={2022},
  publisher={SAGE Publications Sage UK: London, England}
}

@inproceedings{tang2019iot,
  title={Iot passport: A blockchain-based trust framework for collaborative internet-of-things},
  author={Tang, Bo and Kang, Hongjuan and Fan, Jingwen and Li, Qi and Sandhu, Ravi},
  booktitle={Proceedings of the 24th ACM symposium on access control models and technologies},
  pages={83--92},
  year={2019}
}

@ARTICLE{sati2023,
  author={Pathak, Aditya and Al-Anbagi, Irfan and Hamilton, Howard J.},
  journal={IEEE Transactions on Network and Service Management}, 
  title={SATI: Sidechain-Based Access Control \& Trust Mechanism for IoT Networks}, 
  year={2024},
  volume={21},
  number={5},
  pages={5888-5903},
  doi={10.1109/TNSM.2024.3438621},
  ISSN={1932-4537},
  month={Oct}
}

@ARTICLE{fedsc2023,
  author={Fang, Zhou and Dang, Shuping and Yang, Yang and Ge, Zhihui and Li, Xiangcheng and Zhang, Zhenrong},
  journal={IEEE Internet of Things Journal}, 
  title={FedSC: A Sidechain-Enhanced Edge Computing Framework for 6G IoT Multiple Scenarios}, 
  year={2025},
  volume={12},
  number={6},
  pages={6573-6583},
  doi={10.1109/JIOT.2024.3492321},
  ISSN={2327-4662},
  month={March}
}

@ARTICLE{groupchain2023,
  author={Lei, Kai and Du, Maoyu and Huang, Jiyue and Jin, Tong},
  journal={IEEE Transactions on Services Computing}, 
  title={Groupchain: Towards a Scalable Public Blockchain in Fog Computing of IoT Services Computing}, 
  year={2020},
  volume={13},
  number={2},
  pages={252-262},
  doi={10.1109/TSC.2019.2949801}
}

@article{reed2020decentralized,
  title={Decentralized identifiers (dids) v1. 0},
  author={Reed, Drummond and Sporny, Manu and Longley, Dave and Allen, Christopher and Grant, Ryan and Sabadello, Markus and Holt, Jonathan},
  journal={Draft Community Group Report},
  year={2020},
  publisher={W3C Cambridge, MA, USA}
}

@article{sedlmeir2021digital,
  title={Digital identities and verifiable credentials},
  author={Sedlmeir, Johannes and Smethurst, Reilly and Rieger, Alexander and Fridgen, Gilbert},
  journal={Business \& Information Systems Engineering},
  volume={63},
  number={5},
  pages={603--613},
  year={2021},
  publisher={Springer}
}

@inproceedings{salama2023internet,
  title={Internet of intelligent things (IoT)--an overview},
  author={Salama, Ramiz and Al-Turjman, Fadi and Aeri, Manisha and Yadav, Satya Prakash},
  booktitle={2023 International Conference on Computational Intelligence, Communication Technology and Networking (CICTN)},
  pages={801--805},
  year={2023},
  organization={IEEE}
}

@article{shrimali2022blockchain,
  title={Blockchain state-of-the-art: architecture, use cases, consensus, challenges and opportunities},
  author={Shrimali, Bela and Patel, Hiren B},
  journal={Journal of King Saud University-Computer and Information Sciences},
  volume={34},
  number={9},
  pages={6793--6807},
  year={2022},
  publisher={Elsevier}
}

@article{kapassa2021blockchain,
  title={Blockchain application in internet of vehicles: Challenges, contributions and current limitations},
  author={Kapassa, Evgenia and Themistocleous, Marinos and Christodoulou, Klitos and Iosif, Elias},
  journal={Future Internet},
  volume={13},
  number={12},
  pages={313},
  year={2021},
  publisher={MDPI}
}

@inproceedings{gavazzi2023study,
  title={A study of {Multi-Factor} and {Risk-Based} authentication availability},
  author={Gavazzi, Anthony and Williams, Ryan and Kirda, Engin and Lu, Long and King, Andre and Davis, Andy and Leek, Tim},
  booktitle={32nd USENIX Security Symposium (USENIX Security 23)},
  pages={2043--2060},
  year={2023}
}

@article{crosssilo2023,
  title={Efficient Privacy-Preserving Cross-Silo Federated Learning with Multi-Key Homomorphic Encryption},
  author={Omar, Abdullah Al and Yang, Xin and Choo, Euijin and Ardakanian, Omid},
  journal={arXiv preprint arXiv:2505.14797},
  year={2025}
}

@article{reacthe2022,
  title={ReActHE: A homomorphic encryption friendly deep neural network for privacy-preserving biomedical prediction},
  author={Song, Chen and Shi, Xinghua},
  journal={Smart Health},
  volume={32},
  pages={100469},
  year={2024},
  publisher={Elsevier}
}

@inproceedings{hetal2022,
  title={HETAL: Efficient privacy-preserving transfer learning with homomorphic encryption},
  author={Lee, Seewoo and Lee, Garam and Kim, Jung Woo and Shin, Junbum and Lee, Mun-Kyu},
  booktitle={International conference on machine learning},
  pages={19010--19035},
  year={2023},
  organization={PMLR}
}

@article{nnhe2023,
  title={Neural network training with homomorphic encryption},
  author={Mihara, Kentaro and Yamaguchi, Ryohei and Mitsuishi, Miguel and Maruyama, Yusuke},
  journal={arXiv preprint arXiv:2012.13552},
  year={2020}
}

@article{sidechainLandRegistry2021,
  title={Sidechain: storage land registry data using blockchain improve performance of search records},
  author={Yadav, Amrendra Singh and Singh, Nikita and Kushwaha, Dharmender Singh},
  journal={Cluster Computing},
  volume={25},
  number={2},
  pages={1475--1495},
  year={2022},
  publisher={Springer}
}

@article{sidechain5G2022,
  title={Design of high-speed blockchain-based sidechaining peer to peer communication protocol over 5G networks},
  author={Balani, Nisha and Chavan, Pallavi and Ghonghe, Mangesh},
  journal={Multimedia Tools and Applications},
  volume={81},
  number={25},
  pages={36699--36713},
  year={2022},
  publisher={Springer}
}

@article{sidechainAccessControl2022,
  title={An access control model based on blockchain master-sidechain collaboration},
  author={Yang, Liang and Jiang, Rong and Pu, Xuetao and Wang, Chenguang and Yang, Yue and Wang, Meng and Zhang, Lin and Tian, Feifei},
  journal={Cluster Computing},
  volume={27},
  number={1},
  pages={477--497},
  year={2024},
  publisher={Springer}
}

@article{borjigin2024systematic,
  title={Systematic Solutions to Login and Authentication Security Problems: A Dual-Password Login-Authentication Mechanism},
  author={Borjigin, Suyun},
  journal={arXiv preprint arXiv:2404.01803},
  year={2024}
}

@inproceedings{iot1,
  title={A survey: Internet of Things ({IoT}) technologies, applications and challenges},
  author={Shah, Sajjad Hussain and Yaqoob, Ilyas},
  booktitle={2016 IEEE Smart Energy Grid Engineering (SEGE)},
  pages={381--385},
  year={2016},
  publisher={IEEE}
}

@article{iot2,
  title={Internet of Things and its applications: A comprehensive survey},
  author={Hassan, Rosilah and Qamar, Faizan and Hasan, Mohammad Kamrul and Aman, Azana Hafizah Mohd and Ahmed, Amjed Sid},
  journal={Symmetry},
  volume={12},
  number={10},
  pages={1674},
  year={2020},
  publisher={MDPI}
}

@article{edge1,
  title={Edge-computing-driven internet of things: A survey},
  author={Kong, Linghe and Tan, Jinlin and Huang, Junqin and Chen, Guihai and Wang, Shuaitian and Jin, Xi and Zeng, Peng and Khan, Muhammad and Das, Sajal K},
  journal={ACM Computing Surveys},
  volume={55},
  number={8},
  pages={1--41},
  year={2022},
  publisher={ACM New York, NY}
}

@article{edge2,
  title={Edge computing for the Internet of Things: A case study},
  author={Premsankar, Gopika and Di Francesco, Mario and Taleb, Tarik},
  journal={IEEE internet of things journal},
  volume={5},
  number={2},
  pages={1275--1284},
  year={2018},
  publisher={IEEE}
}

@article{jin2024distributed,
  title={Distributed IIoT anomaly detection scheme based on blockchain and federated learning},
  author={Jin, Xiaojun and Ma, Chao and Luo, Song and Zeng, Pengyi and Wei, Yifei},
  journal={Journal of Communications and Networks},
  volume={26},
  number={2},
  pages={252--262},
  year={2024},
  publisher={KICS}
}

@ARTICLE{10197622,
  author={Gai, Fangyu and Niu, Jianyu and Jalalzai, Mohammad M. and Tabatabaee, Seyed Ali and Feng, Chen},
  journal={IEEE Internet of Things Journal}, 
  title={A Secure Sidechain for Decentralized Trading in Internet of Things}, 
  year={2024},
  volume={11},
  number={3},
  pages={4029-4046}
}

@article{salim2022federated,
  title={Federated learning-based secure electronic health record sharing scheme in medical informatics},
  author={Salim, Mikail Mohammed and Park, Jong Hyuk},
  journal={IEEE journal of biomedical and health informatics},
  volume={27},
  number={2},
  pages={617--624},
  year={2022},
  publisher={IEEE}
}

@article{zhao2020idlg,
  title={idlg: Improved deep leakage from gradients},
  author={Zhao, Bo and Mopuri, Konda Reddy and Bilen, Hakan},
  journal={arXiv preprint arXiv:2001.02610},
  year={2020}
}

@misc{iotanalytics2025,
  author       = {{IoT Analytics}},
  title        = {Number of Connected {IoT} Devices Growing 14\% to 21.1 Billion Globally in 2025},
  year         = {2025},
  month        = oct,
  howpublished = {\url{https://iot-analytics.com/number-connected-iot-devices/}},
  note         = {Accessed: March 2026}
}

@article{hammi2018bubbles,
  title={Bubbles of Trust: A decentralized blockchain-based authentication system for IoT},
  author={Hammi, Mohamed Tahar and Hammi, Badis and Bellot, Patrick and Serhrouchni, Ahmed},
  journal={Computers \& Security},
  volume={78},
  pages={126--142},
  year={2018},
  publisher={Elsevier}
}

@article{mcmahan2017learning,
  title={Learning differentially private recurrent language models},
  author={McMahan, H Brendan and Ramage, Daniel and Talwar, Kunal and Zhang, Li},
  journal={arXiv preprint arXiv:1710.06963},
  year={2017}
}

@article{wei2020federated,
  title={Federated learning with differential privacy: Algorithms and performance analysis},
  author={Wei, Kang and Li, Jun and Ding, Ming and Ma, Chuan and Yang, Howard H and Farokhi, Farhad and Jin, Shi and Quek, Tony QS and Poor, H Vincent},
  journal={IEEE transactions on information forensics and security},
  volume={15},
  pages={3454--3469},
  year={2020},
  publisher={IEEE}
}

@article{ding2025avca,
  author  = {Ding, Kai and Xie, Tianxiu and Gai, Keke and Yu, Jing and Guo, Chennan and Fang, Zhengkang and Zhu, Liehuang and Meng, Weizhi},
  title   = {Verifiable Aggregation for Heterogeneous Decentralized Identity in {Internet of Things}},
  journal = {IEEE Internet of Things Journal},
  volume  = {12},
  number  = {23},
  pages   = {49565--49576},
  year    = {2025},
  doi     = {10.1109/JIOT.2025.3608078}
}

@article{wijesundara2025didauth,
  author  = {Wijesundara, W. M. A. B. and Lee, Joong-Sun and Aloupogianni, Eleni and Tith, Dara and Suzuki, Hiroyuki and Obi, Takashi},
  title   = {{DIDAuth-IoTFW}: Decentralized firmware authentication for smart home {IoT} devices using verifiable credentials},
  journal = {Internet of Things},
  volume  = {34},
  pages   = {101788},
  year    = {2025},
  doi     = {10.1016/j.iot.2025.101788}
}

@article{han2025pbfl,
  author  = {Han, Baofu and Li, Bing and Jurdak, Raja and Zhang, Peiyun and Zhang, Hao and Feng, Pan and Yuen, Chau},
  title   = {{PBFL}: A Privacy-Preserving Blockchain-Based Federated Learning Framework With Homomorphic Encryption and Single Masking},
  journal = {IEEE Internet of Things Journal},
  volume  = {12},
  number  = {10},
  pages   = {14229--14243},
  year    = {2025},
  doi     = {10.1109/JIOT.2024.3524632}
}

@article{hu2026hhbfl,
  author  = {Hu, Junxu and Zhang, Ying},
  title   = {{HHB-FL}: Privacy-Preserving Federated Learning via Hierarchical Encryption and Blockchain for Maritime {IoT}},
  journal = {IEEE Internet of Things Journal},
  volume  = {13},
  number  = {5},
  pages   = {8436--8451},
  year    = {2026},
  doi     = {10.1109/JIOT.2025.3641841}
}

@article{wang2025bcpa,
  author  = {Wang, Jingyu and Liu, Lixin and Zhang, Zetian and Hao, Yun and Yang, Hanqing and Yu, Jinling},
  title   = {{BCPA}: A Blockchain-Based Cross-Domain Privacy-Preserving Authentication Scheme in {Internet of Things} Environments},
  journal = {IEEE Internet of Things Journal},
  volume  = {12},
  number  = {22},
  pages   = {47481--47498},
  year    = {2025},
  doi     = {10.1109/JIOT.2025.3601211}
}

@article{ponnuru2025baap,
  author  = {Ponnuru, Raveendra Babu and Kumar, Sathish A. P. and Azab, Mohamed and Alavalapati, Goutham Reddy},
  title   = {{BAAP-FIoT}: Blockchain-Assisted Authentication Protocol for Fog-Enabled {Internet of Things} Environment},
  journal = {IEEE Internet of Things Journal},
  volume  = {12},
  number  = {11},
  pages   = {15681--15696},
  year    = {2025},
  doi     = {10.1109/JIOT.2025.3528746}
}

@article{chen2025lb3as,
  author  = {Chen, Xingxing and Ma, Yuqian and Cheng, Qingfeng and Chen, Xiaofeng and Luo, Xiangyang},
  title   = {{LB3AS}: Lightweight Blockchain-Assisted Anonymous Authentication Scheme for Fog-Cloud-Based {Internet of Medical Things}},
  journal = {IEEE Internet of Things Journal},
  volume  = {12},
  number  = {11},
  pages   = {18098--18114},
  year    = {2025},
  doi     = {10.1109/JIOT.2025.3539428}
}

@article{chen2026bvfl,
  author  = {Chen, Yanliang and Tan, Zuowen and Chen, Ying and Li, Chengnuo},
  title   = {{BVFL}: Bidirectionally Verifiable Federated Learning With Privacy Preserving for Industrial {IoT}},
  journal = {IEEE Internet of Things Journal},
  volume  = {13},
  number  = {7},
  pages   = {14127--14140},
  year    = {2026},
  doi     = {10.1109/JIOT.2025.3647697}
}

@article{mouchet2021multiparty,
  author  = {Mouchet, Christian and Troncoso-Pastoriza, Juan and Bossuat, Jean-Philippe and Hubaux, Jean-Pierre},
  title   = {Multiparty Homomorphic Encryption from Ring-Learning-with-Errors},
  journal = {Proceedings on Privacy Enhancing Technologies},
  volume  = {2021},
  number  = {4},
  pages   = {291--311},
  year    = {2021},
  doi     = {10.2478/popets-2021-0071}
}

@inproceedings{li2021security,
  author    = {Li, Baiyu and Micciancio, Daniele},
  title     = {On the Security of Homomorphic Encryption on Approximate Numbers},
  booktitle = {Advances in Cryptology -- EUROCRYPT 2021},
  pages     = {648--677},
  year      = {2021},
  doi       = {10.1007/978-3-030-77870-5_23}
}

@inproceedings{li2022securing,
  author    = {Li, Baiyu and Micciancio, Daniele and Schultz, Mark and Sorrell, Jessica},
  title     = {Securing Approximate Homomorphic Encryption Using Differential Privacy},
  booktitle = {Advances in Cryptology -- CRYPTO 2022},
  series    = {LNCS},
  volume    = {13507},
  pages     = {560--589},
  year      = {2022},
  doi       = {10.1007/978-3-031-15802-5_20}
}

@inproceedings{boneh2018threshold,
  author    = {Boneh, Dan and Gennaro, Rosario and Goldfeder, Steven and Jain, Aayush and Kim, Sam and Rasmussen, Peter M. R. and Sahai, Amit},
  title     = {Threshold Cryptosystems from Threshold Fully Homomorphic Encryption},
  booktitle = {Advances in Cryptology -- CRYPTO 2018},
  series    = {LNCS},
  volume    = {10991},
  pages     = {565--596},
  year      = {2018},
  doi       = {10.1007/978-3-319-96884-1_19}
}

@inproceedings{albadawi2022openfhe,
  author    = {Al Badawi, Ahmad and Bates, Jack and Bergamaschi, Flavio and Cousins, David Bruce and Erabelli, Saroja and Genise, Nicholas and Halevi, Shai and Hunt, Hamish and Kim, Andrey and Lee, Yongwoo and Liu, Zeyu and Micciancio, Daniele and Quah, Ian and Polyakov, Yuriy and R.V., Saraswathy and Rohloff, Kurt and Saylor, Jonathan and Suponitsky, Dmitriy and Triplett, Matthew and Vaikuntanathan, Vinod and Zucca, Vincent},
  title     = {{OpenFHE}: Open-Source Fully Homomorphic Encryption Library},
  booktitle = {Proceedings of the 10th Workshop on Encrypted Computing \& Applied Homomorphic Cryptography},
  pages     = {53--63},
  year      = {2022},
  doi       = {10.1145/3560827.3563379}
}

@inproceedings{zhou2025zhe,
  author    = {Zhou, Zhelei and Li, Yun and Wang, Yuchen and Yang, Zhaomin and Zhang, Bingsheng and Hong, Cheng and Wei, Tao and Chen, Wenguang},
  title     = {{ZHE}: Efficient Zero-Knowledge Proofs for {HE} Evaluations},
  booktitle = {2025 IEEE Symposium on Security and Privacy (SP)},
  pages     = {3328--3346},
  year      = {2025},
  doi       = {10.1109/SP61157.2025.00199}
}

@misc{viand2023verifiable,
  author       = {Viand, Alexander and Knabenhans, Christian and Hithnawi, Anwar},
  title        = {Verifiable Fully Homomorphic Encryption},
  howpublished = {arXiv:2301.07041},
  year         = {2023}
}

@article{atapoor2024verifiable,
  author  = {Atapoor, Shahla and Baghery, Karim and Pereira, Hilder V. L. and Spiessens, Jannik},
  title   = {Verifiable {FHE} via Lattice-based {SNARKs}},
  journal = {IACR Communications in Cryptology},
  volume  = {1},
  number  = {1},
  year    = {2024},
  doi     = {10.62056/a6ksdkp10}
}

@misc{hsu2019fedavgm,
  author       = {Hsu, Tzu-Ming Harry and Qi, Hang and Brown, Matthew},
  title        = {Measuring the Effects of Non-Identical Data Distribution for Federated Visual Classification},
  howpublished = {arXiv:1909.06335},
  year         = {2019}
}

@inproceedings{abadi2016dp,
  author    = {Abadi, Martin and Chu, Andy and Goodfellow, Ian and McMahan, H. Brendan and Mironov, Ilya and Talwar, Kunal and Zhang, Li},
  title     = {Deep Learning with Differential Privacy},
  booktitle = {Proceedings of the ACM SIGSAC Conference on Computer and Communications Security (CCS)},
  pages     = {308--318},
  year      = {2016},
  doi       = {10.1145/2976749.2978318}
}

@inproceedings{mironov2017rdp,
  author    = {Mironov, Ilya},
  title     = {R\'enyi Differential Privacy},
  booktitle = {IEEE 30th Computer Security Foundations Symposium (CSF)},
  pages     = {263--275},
  year      = {2017},
  doi       = {10.1109/CSF.2017.11}
}

@misc{eip2537,
  author       = {Vlasov, Alex and Olson, Kelly and Stokes, Alex and Sanso, Antonio},
  title        = {{EIP}-2537: Precompile for {BLS12-381} curve operations},
  howpublished = {\url{https://eips.ethereum.org/EIPS/eip-2537}},
  year         = {2020}
}
\end{document}